\expandafter\edef\csname hypers\string @fe\endcsname{\catcode
                                             `\noexpand @=\the\catcode`\@}%
\catcode`\@=11
%
%
\ifx\hyper@utoprocess\hyper@ndefined
\else
 \expandafter\hyper@utoprocess\fi
\ifx\hyperd@ne\hyper@ndefined
 \global\let\hyperd@ne=\relax
\else
 \hypers@fe
 \errhelp{hyperbasics.tex needs to be included only once outside
          of any {...} or \begingroup...\endgroup. You have tried to
          include it more than once. If the previous include was indeed
          outside any groupings, continue and all will be well.}%
 \errmessage{Input this file only once!}%
 \expandafter \fi
%
%
\def\hyperv@rsion{12}%
%
%
\newread\hyperf@le
\def\hyperf@lename{\jobname.hrf}%
\immediate\openin\hyperf@le\hyperf@lename\relax
\ifeof\hyperf@le\relax
 \immediate\closein\hyperf@le\relax
\else
 \immediate\closein\hyperf@le\relax
 \input \hyperf@lename
\fi
%
%
\newwrite\hyperf@le
\immediate\openout\hyperf@le\hyperf@lename
%
%
\newtoks\hypert@ks
%
%
\edef\hypert@mp{\catcode`\noexpand\%=\the\catcode`\%}
\catcode`\%=12
\def\hyperp@rcent{
\hypert@mp
\edef\hypert@mp{\catcode`\noexpand\#=\the\catcode`\#}%
\catcode`\#=12
\def\hyperh@sh{#}%
\hypert@mp
\let\hypert@mp=\relax
\let\hyper@nd=\relax
\def\hyperbl@nk{ }
\def\hyperstr@pquote#1"#2\hyper@nd{
   #1
   \ifx\hyper@nd#2\hyper@nd
   \else\hyperp@rcent22\hyperstr@pquote#2\hyper@nd\fi}%
\def\hyperstr@pblank#1 #2\hyper@nd{
   #1
   \ifx\hyper@nd#2\hyper@nd
   \else\hyperp@rcent20\hyperstr@pblank#2\hyper@nd\fi}
\long\def\hyper@nchor#1#2{\edef\hyperm@cro{html:<A #1>}%
                          \special\expandafter{\hyperm@cro}%
                          {#2}}%
\def\hyper@atm@ning#1->#2\hyper@nd{#2}
\def\hyperlink{\protect\hyperlink@}
\def\hyperlink@{{\catcode\expandafter`\noexpand\#=12 
                 \catcode\expandafter`\noexpand\%=12 
                 \catcode\expandafter`\noexpand\~=12
                \expandafter}\hyperlink@@}
\def\hyperlink@@#1{\protect\hyperlink@@@{#1}}
\def\hyperlink@@@#1{\edef\hypert@mp{#1}%
               \edef\hypert@mp{\expandafter\hyper@atm@ning\meaning\hypert@mp
                               \hyper@nd}%
               \edef\hypert@mp{\expandafter\hyperstr@pquote%
                               \hypert@mp"\hyper@nd}%
               \edef\hypert@mp{\expandafter\expandafter\expandafter
                               \hyperstr@pblank\expandafter%
                               \hypert@mp\hyperbl@nk\hyper@nd}%
               \hyper@nchor{href=\expandafter"\hypert@mp"}}%
\def\hypertarget#1{\edef\hypert@mp{#1}%
               \edef\hypert@mp{\expandafter\hyper@atm@ning\meaning\hypert@mp
                               \hyper@nd}%
               \edef\hypert@mp{\expandafter\hyperstr@pquote%
                               \hypert@mp"\hyper@nd}%
               \edef\hypert@mp{\expandafter\expandafter\expandafter
                               \hyperstr@pblank\expandafter%
                               \hypert@mp\hyperbl@nk\hyper@nd}%
               \hyper@nchor{name=\expandafter"\hypert@mp"}}%
\def\hyperref{\afterassignment\hyperr@f\let\hyperp@ram}
\def\hyperr@f{\ifx\hyperp@ram{\iffalse}\fi
               \expandafter\expandafter\expandafter\hyperr@@
               \expandafter{%
              \else
               \iffalse}\fi
               \ifx\hyperp@ram\hyper@ndefined
                 \message{Undefined reference}%
                 \def\hyperp@r@m{{}{undefined}{}}%
               \else
                 \edef\hyperp@r@m{\hyperp@ram}%
               \fi
               \expandafter\expandafter\expandafter\hyperr@@
               \expandafter\hyperp@r@m
              \fi}%
\def\hyperr@@#1#2#3{\ifx\hyper@ndefined#1\hyper@ndefined
                    \hypert@ks\expandafter{\hyperh@sh#2.#3}%
                    \else
                     \ifx\hyper@ndefined#2#3\hyper@ndefined
                      \hypert@ks{#1}%
                     \else
                      \def\hypert@mp{#1}%
                      \hypert@ks\expandafter\expandafter\expandafter
                      {\expandafter\hypert@mp\hyperh@sh#2.#3}%
                     \fi
                    \fi
                    \expandafter\hyperlink\expandafter{\the\hypert@ks}}%
\def\hyperdef#1#2#3{{\escapechar=`\\\relax
                     \edef\hyper@t@mp@{\hyperstr@pquote#2.#3"\hyper@nd}%
                     \expandafter\ifx\csname hyperd@\meaning\hyper@t@mp@
                     \endcsname
                     \relax
                     \expandafter\gdef\csname hyperd@\meaning\hyper@t@mp@
                     \endcsname{}%
                     \gdef#1{{}{\hyperstr@pquote#2"\hyper@nd}%
                               {\hyperstr@pquote#3"\hyper@nd}}%
                     \immediate\write\hyperf@le{\def\noexpand#1{{}%
                        {\noexpand\hyperstr@pquote#2"\noexpand\hyper@nd}%
                        {\noexpand\hyperstr@pquote#3"\noexpand\hyper@nd}}}%
                     \xdef\hyper@t@mp@{\global\let\noexpand\hyper@t@mp@=\relax
                                       \noexpand\hypertarget{\hyper@t@mp@}}%
                     \global\hypert@ks={\hyper@t@mp@}%
                     \else
                     \message\expandafter{\expandafter'\hyper@t@mp@' duplicate}%
		     \def\hyper@@tmp@{\hyperdef{#1}{#2}}%
		     \edef\hyper@@tmp@@{{#3@}}%
                     \global\let\hyper@t@mp@=\relax
                     \global\hypert@ks=\expandafter\expandafter
		     \expandafter{\expandafter\hyper@@tmp@\hyper@@tmp@@}%
                     \fi}\the\hypert@ks}%

\def\hyper@nique#1#2#3#4{{\escapechar=`\\\relax
                     \edef\hyper@t@mp@{\hyperstr@pquote#2.#3"\hyper@nd}%
                     \expandafter\ifx\csname hyperd@\meaning\hyper@t@mp@
                     \endcsname
                     \relax
                     \gdef#1{{}{\hyperstr@pquote#2"\hyper@nd}%
                               {\hyperstr@pquote#3"\hyper@nd}}%
                     \global\let\hyper@t@mp@=\relax
                     #4%
                     \else
		     \def\hyper@@tmp@{\hyper@nique{#1}{#2}}%
		     \edef\hyper@@tmp@@{{#3@}}%
                     \global\let\hyper@t@mp@=\relax
   		     \expandafter\hyper@@tmp@\hyper@@tmp@@{#4}%
                     \fi}}%

\ifx\protect\hyper@ndefined\let\protect=\relax\fi
\let\hyper@@@@=\relax
\def\hyper@@{\let\hyper@@@=\relax}%
\hyper@@
\def\hyper@{\relax\let\hyper@@@\noexpand\hyper@\noexpand}%
\def\hyperpr@ref{\hyper@@\hyperref}
\def\hyperpr@link{\hyper@@\hyperlink}
\def\hyperpr@def{\hyper@@\hyperdef}
\let\hyper@marker=\relax
\def\hyper@@tokenize#1\hyper@marker{#1}
\def\hyper@tokenize{\expandafter\endgroup\hyper@@tokenize}
\def\hyperpr@tokenize{\hyper@@\hyper@tokenize}

\edef\href{\begingroup\catcode`\string @=11
            \hyper@\hyperpr@tokenize\hyper@\hyperpr@link
            \hyper@marker}
\let\hname\hypertarget
\def\allowoncemore{\def\hyper@utoprocess{\let\hyper@utoprocess=\hyper@ndefined
                                         \hypers@fe }}%
%
%
\hypers@fe
 

\input amssym.tex 

\def\unredoffs{}
\tolerance=1000\hfuzz=2pt\def\fontflag{cm}
\catcode`\@=11 
\ifx\hyperdef\UNd@FiNeD\def\hyperdef#1#2#3#4{#4}\def\hyperref#1#2#3#4{#4}\def\href#1#2{#2}\fi
\magnification=1200\unredoffs\baselineskip=16pt plus 2pt minus 1pt
\def\Title#1#2{\nopagenumbers\rightline{#1}%
\vskip 1in\centerline{#2}\vskip .5in\pageno=0}
\def\Date#1{\vfill\leftline{#1}\tenpoint\supereject%
\footline={\hss\tenrm\hyperdef\hypernoname{page}\folio\folio\hss}}%

{\count255=\time\divide\count255 by 60 \xdef\hourmin{\number\count255}
 \multiply\count255 by-60\advance\count255 by\time
 \xdef\hourmin{\hourmin:\ifnum\count255<10 0\fi\the\count255}
}
\def\date{\number\day.\number\month.\number\year\ at \hourmin}

\def\draft{\message{ DRAFTMODE }\def\draftdate{{\rm Preliminary draft: \date}}%
\headline={\hfil\draftdate}\writelabels\baselineskip=20pt plus 2pt minus 2pt}
\def\nolabels{\def\wrlabeL##1{}\def\eqlabeL##1{}\def\reflabeL##1{}}
\def\writelabels{\def\wrlabeL##1{\leavevmode\vadjust{\rlap{\smash%
{\line{{\escapechar=` \hfill\rlap{\sevenrm\hskip.03in\string##1}}}}}}}%
\def\eqlabeL##1{{\escapechar-1\rlap{\sevenrm\hskip.05in\string##1}}}%
\def\reflabeL##1{\noexpand\llap{\noexpand\sevenrm\string\string\string##1}}}
\nolabels

\global\newcount\secno \global\secno=0
\global\newcount\meqno \global\meqno=1
\def\s@csym{}

\def\newsec#1\par{\global\advance\secno by1%
{\toks0{#1}\message{(\the\secno. \the\toks0)}}%
\global\subsecno=0\eqnres@t\let\s@csym\secsym\xdef\secn@m{\the\secno}\noindent
{\bf\hyperdef\hypernoname{section}{\the\secno}{\the\secno.} #1}%
\writetoca{{\string\hyperref{}{section}{\the\secno}{\bf \the\secno\quad}} {\bf #1}}\par%
\nobreak\medskip\nobreak\noindent\ignorespaces}
\def\eqnres@t{\xdef\secsym{\the\secno.}\global\meqno=1\bigbreak\bigskip}
\def\sequentialequations{\def\eqnres@t{\bigbreak}}\xdef\secsym{}

\global\newcount\subsecno \global\subsecno=0
\def\subsec#1\par{\global\advance\subsecno by1%
{\toks0{#1}\message{(\s@csym\the\subsecno. \the\toks0)}}%
\global\subsubsecno=0%
\ifnum\lastpenalty>9000\else\bigbreak\fi
\noindent{\it\hyperdef\hypernoname{subsection}{\secn@m.\the\subsecno}%
{\secn@m.\the\subsecno.} #1}\writetoca{\string\hskip1.45cm
{\string\hyperref{}{subsection}{\secn@m.\the\subsecno}{\secn@m.\the\subsecno.}}
{#1}}\par\nobreak\medskip\nobreak\noindent\ignorespaces}

\global\newcount\subsubsecno \global\subsubsecno=0
\def\subsubsec#1\par{\global\advance\subsubsecno by1%
{\toks0{#1}\message{(\secn@m.\the\subsecno.\the\subsubsecno. \the\toks0)}}%
\global\subsubsubsecno=0%
\ifnum\lastpenalty>9000\else\bigbreak\fi
\noindent{\it\hyperdef\hypernoname{subsubsection}{\secn@m.\the\subsecno\the\subsubsecno}%
{\secn@m.\the\subsecno.\the\subsubsecno.} #1}
\par\nobreak\medskip\nobreak\noindent\ignorespaces}

\global\newcount\subsubsubsecno \global\subsubsubsecno=0
\def\subsubsubsec#1\par{\global\advance\subsubsubsecno by1%
{\toks0{#1}\message{(\secn@m.\the\subsecno.\the\subsubsecno.\the\subsubsubsecno \the\toks0)}}%
\ifnum\lastpenalty>9000\else\bigbreak\fi
\noindent{\it\hyperdef\hypernoname{subsubsection}{\secn@m.\the\subsecno\the\subsubsecno\the\subsubsubsecno}%
{\secn@m.\the\subsecno.\the\subsubsecno.\the\subsubsubsecno.} #1}%
\par\nobreak\medskip\nobreak\noindent\ignorespaces}


\def\newnewsec#1#2\par{\global\advance\secno by1%
{\toks0{#2}\message{(\secn@m. \the\toks0)}}%
\global\subsecno=0\global\subsubsecno=0\eqnres@t\let\s@csym\secsym\xdef\secn@m{\the\secno}\noindent
\ifnum\lastpenalty>9000\else\bigbreak\fi
\noindent{\bf\hyperdef\hypernoname{section}{\secn@m}{\secn@m.} #2}%
\writetoca{{\string\hyperref{}{section}{\the\secno}{\bf \the\secno\quad}} {\bf #2}}
\DefWarn#1%
\xdef#1{\noexpand\hyperref{}{section}{\the\secno}%
{\the\secno}}\writedef{#1\leftbracket#1}\wrlabeL{#1=#1}%
\par\nobreak\medskip\nobreak\noindent\ignorespaces}

\def\newsubsec#1#2\par{\global\advance\subsecno by1%
{\toks0{#2}\message{(\secn@m.\the\subsecno. \the\toks0)}}%
\global\subsubsecno=0%
\ifnum\lastpenalty>9000\else\bigbreak\fi
\noindent{\it\hyperdef\hypernoname{subsection}{\secn@m.\the\subsecno}%
{\secn@m.\the\subsecno.} #2}
\DefWarn#1%
\xdef#1{\noexpand\hyperref{}{subsection}{\secn@m.\the\subsecno}%
{\secn@m.\the\subsecno}}\writedef{#1\leftbracket#1}\wrlabeL{#1=#1}%
\writetoca{\string\hskip1.45cm
{\string\hyperref{}{subsection}{\secn@m.\the\subsecno}{\secn@m.\the\subsecno.}}
{#2}}%
\par\nobreak\medskip\nobreak\noindent\ignorespaces}

\def\newsubsecstar#1#2\par{\global\advance\subsecno by1%
{\toks0{#2}\message{(\secn@m.\the\subsecno. \the\toks0)}}%
\global\subsubsecno=0%
\ifnum\lastpenalty>9000\else\bigbreak\fi
\noindent{\it\hyperdef\hypernoname{subsection}{\secn@m.\the\subsecno}%
{\secn@m.\the\subsecno.} #2}
\DefWarn#1%
\xdef#1{\noexpand\hyperref{}{subsection}{\secn@m.\the\subsecno}%
{\secn@m.\the\subsecno}}\writedef{#1\leftbracket#1}\wrlabeL{#1=#1}%
\par\nobreak\medskip\nobreak\noindent\ignorespaces}

\def\newsubsubsec#1#2\par{\global\advance\subsubsecno by1%
{\toks0{#2}\message{(\secn@m.\the\subsecno.\the\subsubsecno. \the\toks0)}}%
\global\subsubsubsecno=0%
\ifnum\lastpenalty>9000\else\bigbreak\fi
\noindent{\it\hyperdef\hypernoname{subsubsection}{\secn@m.\the\subsecno.\the\subsubsecno}%
{\secn@m.\the\subsecno.\the\subsubsecno.} #2}
\DefWarn#1%
\xdef#1{\noexpand\hyperref{}{subsubsection}{\secn@m.\the\subsecno.\the\subsubsecno}%
{\secn@m.\the\subsecno.\the\subsubsecno}}\writedef{#1\leftbracket#1}\wrlabeL{#1=#1}%
\par\nobreak\medskip\nobreak\noindent\ignorespaces}

\def\newsubsubsubsec#1#2\par{\global\advance\subsubsubsecno by1%
{\toks0{#2}\message{(\secn@m.\the\subsecno.\the\subsubsecno.\the\subsubsubsecno \the\toks0)}}%
\ifnum\lastpenalty>9000\else\bigbreak\fi
\noindent{\it\hyperdef\hypernoname{subsubsection}{\secn@m.\the\subsecno\the\subsubsecno\the\subsubsubsecno}%
{\secn@m.\the\subsecno.\the\subsubsecno.\the\subsubsubsecno.} #2}
\DefWarn#1%
\xdef#1{\noexpand\hyperref{}{subsubsubsection}{\secn@m.\the\subsecno.\the\subsubsecno.\the\subsubsubsecno}%
{\secn@m.\the\subsecno.\the\subsubsecno.\the\subsubsubsecno}}\writedef{#1\leftbracket#1}\wrlabeL{#1=#1}%
\par\nobreak\medskip\nobreak\noindent\ignorespaces}

\def\appendix#1#2{\global\meqno=1\global\subsecno=0\global\subsubsecno=0\xdef\secsym{\hbox{#1.}}%
\bigbreak\bigskip\noindent{\bf Appendix \hyperdef\hypernoname{appendix}{#1}%
{#1.} #2}{\toks0{(#1. #2)}\message{\the\toks0}}%
\xdef\s@csym{#1.}\xdef\secn@m{#1}%
\writetoca{{\string\hyperref{}{appendix}{#1}{\bf {#1}\quad}} {\bf #2}}%
\par\nobreak\medskip\nobreak}

%
\def\checkm@de#1#2{\ifmmode{\def\f@rst##1{##1}\hyperdef\hypernoname{equation}%
{#1}{#2}}\else\hyperref{}{equation}{#1}{#2}\fi}
\def\eqnn#1{\DefWarn#1\xdef #1{(\noexpand\relax\noexpand\checkm@de%
{\s@csym\the\meqno}{\secsym\the\meqno})}%
\wrlabeL#1\writedef{#1\leftbracket#1}\global\advance\meqno by1}
\def\f@rst#1{\c@t#1a\em@ark}\def\c@t#1#2\em@ark{#1}
\def\eqna#1{\DefWarn#1\wrlabeL{#1$\{\}$}%
\xdef #1##1{(\noexpand\relax\noexpand\checkm@de%
{\s@csym\the\meqno\noexpand\f@rst{##1}1}{\hbox{$\secsym\the\meqno##1$}})}
\writedef{#1\numbersign1\leftbracket#1{\numbersign1}}\global\advance\meqno by1}
\def\eqn#1#2{\DefWarn#1%
\xdef #1{(\noexpand\hyperref{}{equation}{\s@csym\the\meqno}%
{\secsym\the\meqno})}$$#2\eqno(\hyperdef\hypernoname{equation}%
{\s@csym\the\meqno}{\secsym\the\meqno})\eqlabeL#1$$%
\writedef{#1\leftbracket#1}\global\advance\meqno by1}
\def\xeqn{\expandafter\xe@n}\def\xe@n(#1){#1}
\def\xeqna#1{\expandafter\xe@n#1}
\def\eqns#1{(\e@ns #1{\hbox{}})}
\def\e@ns#1{\ifx\UNd@FiNeD#1\message{eqnlabel \string#1 is undefined.}%
\xdef#1{(?.?)}\fi{\let\hyperref=\relax\xdef\next{#1}}%
\ifx\next\em@rk\def\next{}\else%
\ifx\next#1\xeqn#1\else\def\n@xt{#1}\ifx\n@xt\next#1\else\xeqna#1\fi
\fi\let\next=\e@ns\fi\next}
\def\etag#1{\eqnn#1\eqno#1}\def\etaga#1{\eqna#1\eqno#1}
\def\DefWarn#1{}
%
\newskip\footskip\footskip14pt plus 1pt minus 1pt 
\def\footnotefont{\ninepoint}\def\f@t#1{\footnotefont #1\@foot}
\def\f@@t{\baselineskip\footskip\bgroup\footnotefont\aftergroup\@foot\let\next}
\setbox\strutbox=\hbox{\vrule height9.5pt depth4.5pt width0pt}
\global\newcount\ftno \global\ftno=0
\def\foot{\global\advance\ftno by1\def\foot@rg{\hyperref{}{footnote}%
{\the\ftno}{\the\ftno}\xdef\foot@rg{\noexpand\hyperdef\noexpand\hypernoname%
{footnote}{\the\ftno}{\the\ftno}}}\footnote{$^{\foot@rg}$}}
%
%
%
\global\newcount\refno \global\refno=1
\newwrite\rfile
\def\ref{[\hyperref{}{reference}{\the\refno}{\the\refno}]\nref}
\def\nref#1{\DefWarn#1%
\xdef#1{[\noexpand\hyperref{}{reference}{\the\refno}{\the\refno}]}%
\writedef{#1\leftbracket#1}%
\ifnum\refno=1\immediate\openout\rfile=\jobname.refs\fi
\chardef\wfile=\rfile\immediate\write\rfile{\noexpand\item{[\noexpand\hyperdef%
\noexpand\hypernoname{reference}{\the\refno}{\the\refno}]\ }%
\reflabeL{#1\hskip.31in}\pctsign}\global\advance\refno by1\findarg}
\def\findarg#1#{\begingroup\obeylines\newlinechar=`\^^M\pass@rg}
{\obeylines\gdef\pass@rg#1{\writ@line\relax #1^^M\hbox{}^^M}%
\gdef\writ@line#1^^M{\expandafter\toks0\expandafter{\striprel@x #1}%
\edef\next{\the\toks0}\ifx\next\em@rk\let\next=\endgroup\else\ifx\next\empty%
\else\immediate\write\wfile{\the\toks0}\fi\let\next=\writ@line\fi\next\relax}}
\def\striprel@x#1{} \def\em@rk{\hbox{}}
\def\lref{\begingroup\obeylines\lr@f}
\def\lr@f#1#2{\DefWarn#1\gdef#1{\let#1=\UNd@FiNeD\ref#1{#2}}\endgroup\unskip}
\def\semi{;\hfil\break}
\def\addref#1{\immediate\write\rfile{\noexpand\item{}#1}} 
\def\listrefs{\vfill\supereject\immediate\closeout\rfile\writestoppt
\baselineskip=\footskip\centerline{{\bf References}}\bigskip{\parindent=20pt%
\frenchspacing\escapechar=` \input \jobname.refs\vfill\eject}\nonfrenchspacing}
\def\startrefs#1{\immediate\openout\rfile=\jobname.refs\refno=#1}
\def\xref{\expandafter\xr@f}\def\xr@f[#1]{#1}
\def\refs#1{\count255=1[\r@fs #1{\hbox{}}]}
\def\r@fs#1{\ifx\UNd@FiNeD#1\message{reflabel \string#1 is undefined.}%
\nref#1{need to supply reference \string#1.}\fi%
\vphantom{\hphantom{#1}}{\let\hyperref=\relax\xdef\next{#1}}%
\ifx\next\em@rk\def\next{}%
\else\ifx\next#1\ifodd\count255\relax\xref#1\count255=0\fi%
\else#1\count255=1\fi\let\next=\r@fs\fi\next}
\def\figures{\centerline{{\bf Figure Captions}}\medskip\parindent=40pt%
\def\fig##1##2{\medskip\item{Fig.~\hyperdef\hypernoname{figure}{##1}{##1}.  }%
##2}}
%
\newwrite\ffile\global\newcount\figno \global\figno=1
\def\fig{fig.~\hyperref{}{figure}{\the\figno}{\the\figno}\nfig}
\def\nfig#1{\DefWarn#1%
\xdef#1{fig.~\noexpand\hyperref{}{figure}{\the\figno}{\the\figno}}%
\writedef{#1\leftbracket fig.\noexpand~\xfig#1}%
\ifnum\figno=1\immediate\openout\ffile=\jobname.figs\fi\chardef\wfile=\ffile%
{\let\hyperref=\relax
\immediate\write\ffile{\noexpand\medskip\noexpand\item{Fig.\ %
\noexpand\hyperdef\noexpand\hypernoname{figure}{\the\figno}{\the\figno}. }
\reflabeL{#1\hskip.55in}\pctsign}}\global\advance\figno by1\findarg}
\def\xfig{\expandafter\xf@g}\def\xf@g fig.\penalty\@M\ {}
\def\figs#1{figs.~\f@gs #1{\hbox{}}}
\def\f@gs#1{{\let\hyperref=\relax\xdef\next{#1}}\ifx\next\em@rk\def\next{}\else
\ifx\next#1\xfig #1\else#1\fi\let\next=\f@gs\fi\next}
%
\def\figin{\epsfcheck\figin}\def\figins{\epsfcheck\figins}
\def\epsfcheck{\ifx\epsfbox\UnDeFiNeD
\message{(NO epsf.tex, FIGURES WILL BE IGNORED)}
\gdef\figin##1{\vskip2in}\gdef\figins##1{\hskip.5in}
\else\message{(FIGURES WILL BE INCLUDED)}%
\gdef\figin##1{##1}\gdef\figins##1{##1}\fi}
\def\figinsert{\goodbreak\topinsert}
\def\ifig#1#2#3{\DefWarn#1\xdef#1{fig.~\the\figno}
\writedef{#1\leftbracket fig.\noexpand~\the\figno}%
\figinsert\figin{\centerline{#3}}
\smallskip
\leftskip=0pt \rightskip=0pt
\baselineskip12pt\noindent
{{\bf Fig.~\the\figno}\ \ninepoint #2}
\medskip
\global\advance\figno by1\par\endinsert}
\newwrite\lfile
{\escapechar-1\xdef\pctsign{\string\%}\xdef\leftbracket{\string\{}
\xdef\rightbracket{\string\}}\xdef\numbersign{\string\#}}
\def\writedefs{\immediate\openout\lfile=label.defs \def\writedef##1{%
{\let\hyperref=\relax\let\hyperdef=\relax\let\hypernoname=\relax
 \immediate\write\lfile{\string\checkdef\string##1\rightbracket}}}}%
\def\writestop{\def\writestoppt{\immediate\write\lfile{\string\pageno
 \the\pageno\string\startrefs\leftbracket\the\refno\rightbracket
 \string\def\string\secsym\leftbracket\secsym\rightbracket
 \string\secno\the\secno\string\meqno\the\meqno}\immediate\closeout\lfile}}
\def\writestoppt{}\def\writedef#1{}

\def\seclab#1\par{\DefWarn#1%
\xdef #1{\noexpand\hyperref{}{section}{\the\secno}{\the\secno}}%
\writedef{#1\leftbracket#1}\wrlabeL{#1=#1}\par%
\nobreak\medskip\nobreak\noindent\ignorespaces}
\def\subseclab#1\par{\DefWarn#1%
\xdef #1{\noexpand\hyperref{}{subsection}{\the\secno.\the\subsecno}%
{\the\secno.\the\subsecno}}\writedef{#1\leftbracket#1}\wrlabeL{#1=#1}\par%
\nobreak\medskip\nobreak\noindent\ignorespaces}
\def\subsubseclab#1\par{\DefWarn#1%
\xdef#1{\noexpand\hyperref{}{subsubsection}{\the\secno.\the\subsecno.\the\subsubsecno}%
{\the\secno.\the\subsecno.\the\subsubsecno}}\writedef{#1\leftbracket#1}\wrlabeL{#1=#1}\par%
\nobreak\medskip\nobreak\noindent\ignorespaces}
\def\applab#1\par{\DefWarn#1%
\xdef#1{\noexpand\hyperref{}{appendix}{\secn@m}{\secn@m}}%
\writedef{#1\leftbracket#1}\wrlabeL{#1=#1}%
\par\nobreak\medskip\nobreak\noindent\ignorespaces}
\def\appsublab#1{\DefWarn#1%
\xdef #1{\noexpand\hyperref{}{appendix}{\secn@m.\the\subsecno}{\secn@m.\the\subsecno}}%
\writedef{#1\leftbracket#1}\wrlabeL{#1=#1}}
\newwrite\tfile \def\writetoca#1{}
\def\leaderfill{\leaders\hbox to 1em{\hss.\hss}\hfill}
\def\writetoc{\immediate\openout\tfile=\jobname.toc
   \def\writetoca##1{{\edef\next{\write\tfile{\noindent ##1
   \string\leaderfill{
   \string\hyperref{}{page}{\noexpand\number\pageno}%
   {\noexpand\number\pageno}} \par}}\next}}
}
\newread\ch@ckfile
\def\listtoc{\immediate\closeout\tfile\immediate\openin\ch@ckfile=\jobname.toc
\ifeof\ch@ckfile\message{no file \jobname.toc, no table of contents this pass}%
\else\closein\ch@ckfile\centerline{\bf Contents}\nobreak\medskip%
{\baselineskip=15.5pt\footnotefont\parskip=0pt\catcode`\@=11\input\jobname.toc
\catcode`\@=12\bigbreak\bigskip}\fi}
\catcode`\@=12 
\font\authorfont=cmcsc10
\def\tenpoint{\def\rm{\fam0\tenrm}
\textfont0=\tenrm \scriptfont0=\sevenrm \scriptscriptfont0=\fiverm
\textfont1=\teni  \scriptfont1=\seveni  \scriptscriptfont1=\fivei
\textfont2=\tensy \scriptfont2=\sevensy \scriptscriptfont2=\fivesy
\textfont\itfam=\tenit \def\it{\fam\itfam\tenit}\def\footnotefont{\ninepoint}%
\textfont\bffam=\tenbf \def\bf{\fam\bffam\tenbf}\def\sl{\fam\slfam\tensl}\rm}
\font\ninerm=cmr9 \font\sixrm=cmr6 \font\ninei=cmmi9 \font\sixi=cmmi6
\font\ninesy=cmsy9 \font\sixsy=cmsy6 \font\ninebf=cmbx9
\font\nineit=cmti9 \font\ninesl=cmsl9 \skewchar\ninei='177
\skewchar\sixi='177 \skewchar\ninesy='60 \skewchar\sixsy='60
\def\ninepoint{\def\rm{\fam0\ninerm}
\textfont0=\ninerm \scriptfont0=\sixrm \scriptscriptfont0=\fiverm
\textfont1=\ninei \scriptfont1=\sixi \scriptscriptfont1=\fivei
\textfont2=\ninesy \scriptfont2=\sixsy \scriptscriptfont2=\fivesy
\textfont\itfam=\ninei \def\it{\fam\itfam\nineit}\def\sl{\fam\slfam\ninesl}%
\textfont\bffam=\ninebf \def\bf{\fam\bffam\ninebf}\rm}

\font\eightrm=cmr8
\font\eighti=cmmi8
\font\eightsy=cmsy8
\font\eightbf=cmbx8
\font\eighttt=cmtt8
\font\eightit=cmti8
\font\eightsl=cmsl8
\font\sixbf=cmbx6

\newskip\ttglue
\def\eightpoint{\def\rm{\fam0\eightrm}
  \textfont0=\eightrm \scriptfont0=\sixrm \scriptscriptfont0=\fiverm
  \textfont1=\eighti  \scriptfont1=\sixi  \scriptscriptfont1=\fivei
  \textfont2=\eightsy \scriptfont2=\sixsy \scriptscriptfont2=\fivesy
  \textfont3=\tenex   \scriptfont3=\tenex \scriptscriptfont3=\tenex
  \textfont\itfam=\eightit  \def\it{\fam\itfam\eightit}%
  \textfont\slfam=\eightsl  \def\sl{\fam\slfam\eightsl}%
  \textfont\ttfam=\eighttt  \def\tt{\fam\ttfam\eighttt}%
  \textfont\bffam=\eightbf  \scriptfont\bffam=\sixbf
   \scriptscriptfont\bffam=\fivebf  \def\bf{\fam\bffam\eightbf}%
  \tt \ttglue=.5em plus.25em minus.15em
  \normalbaselineskip=9pt
  \setbox\strutbox=\hbox{\vrule height7pt depth2pt width0pt}%
  \let\sc=\sixrm  \let\big=\eightbig  \normalbaselines\rm}
\hyphenation{anom-aly anom-alies coun-ter-term coun-ter-terms}

\def\tikzcaption#1#2{\DefWarn#1\xdef#1{Fig.~\the\figno}
\writedef{#1\leftbracket Fig.\noexpand~\the\figno}%
{
\smallskip
\leftskip=20pt \rightskip=20pt \baselineskip12pt\noindent
{{\bf Fig.~\the\figno}\ \ninepoint #2}
\bigskip
\global\advance\figno by1 \par}}

\def\ntoalpha#1{%
\ifcase#1%
@%
\or A\or B\or C\or D\or E\or F\or G\or H\or I\or J\or K\or L\or M%
\fi
}

\global\newcount\appno \global\appno=1
\def\applab#1{\xdef #1{\ntoalpha{\appno}}\writedef{#1\leftbracket#1}\wrlabeL{#1=#1}
\global\advance\appno by1}

\def\preprint#1 #2\par{\rightline{\vbox{\baselineskip12pt\hbox{#1}\hbox{#2}}}\vskip2cm}
%
\def\title#1\par{\centerline{\bf #1}\nopagenumbers\pageno=0}
\def\author#1\par{\bigskip\bigskip\centerline{#1}}

\newcount\addressno

\def\email#1#2{
\footnote{\null}{\kern-\parindent \llap{$^#1$\hskip1pt}email: #2}}

\def\startcenter{%
  \par
  \begingroup
  \leftskip=0pt plus 1fil
  \rightskip=\leftskip
  \parindent=0pt
  \parfillskip=0pt
}
\def\stopcenter{\endgroup}

\def\address{\bigskip%
  \ifnum\the\addressno=0\else\stopcenter\endgroup\fi
  \advance\addressno by 1%
  \begingroup
  \startcenter
  \it
  \obeylines
  \addressAux
}
\def\addressAux#1{#1}

\def\abstract{\stopcenter\endgroup\bigskip\bigskip\noindent}

\def\Dsl{\,\raise.15ex\hbox{/}\mkern-13.5mu D} 
\def\dsl{\raise.15ex\hbox{/}\kern-.57em\partial}
\def\tr{{\rm tr}} \def\Tr{{\rm Tr}}
\def\boxeqn#1{\vcenter{\vbox{\hrule\hbox{\vrule\kern3pt\vbox{\kern3pt
	\hbox{${\displaystyle #1}$}\kern3pt}\kern3pt\vrule}\hrule}}}
\def\grad#1{\,\nabla\!_{{#1}}\,}
\def\gradgrad#1#2{\,\nabla\!_{{#1}}\nabla\!_{{#2}}\,}
\def\lform{\hbox{$\sqcup$}\llap{\hbox{$\sqcap$}}}
\def\lie{\hbox{\it\$}} 

\def\ap{{\alpha^{\prime}}}
\def\halfap#1{\Big({\ap\over 2}\Big)^{\mkern-4mu #1}}
\def\a{\alpha}
\def\b{{\beta}}
\def\g{{\gamma}}
\def\d{{\delta}}
\def\e{{\epsilon}}
\def\l{\lambda}
\def\k{{\kappa}}
\def\s{{\sigma}}
\def\t{{\theta}}
\def\om{{\omega}}
\def\lb{{\overline\lambda}}
\def\llb{(\l\lb)}
\def\wb{{\overline w}}
\def\half{{1\over 2}}
\def\p{{\partial}}
\def\pb{{\overline\partial}}
\def\tb{{\overline\theta}}
\def\bar{\overline}
\def\({\left(}
\def\){\right)}
\def\dz{{\rm d}z}

\def\cA{{\cal A}}
\def\cB{{\cal B}}
\def\cC{{\cal C}}
\def\cF{{\cal F}}
\def\cI{{\cal I}}
\def\cJ{{\cal J}}
\def\cK{{\cal K}}
\def\cL{{\cal L}}
\def\cP{{\cal P}}
\def\cT{{\cal T}}
\def\cV{{\cal V}}
\def\cW{{\cal W}}
\def\cY{{\cal Y}}
\def\cZ{{\cal Z}}

\def\bV{{\Bbb V}}
\def\bA{{\Bbb A}}
\def\bW{{\Bbb W}}
\def\bF{{\Bbb F}}

\def\Box{\square}
\def\AYM{A^{\rm SYM}}

\def\psum{\mathop{\sum\nolimits'}}

\def\len#1{{%
\def\Dlen{\left|\mkern-1mu #1\mkern -0.5mu\right|}%
\def\Sslen{\left|\mkern-1.3mu #1\mkern -1.3mu\right|}%
\def\SSlen{\left|\mkern-2.8mu #1\mkern-1.3mu\right|}%
\mathchoice{\Dlen}{\Dlen}{\Sslen}{\SSlen}}}

\def\perm#1{{\rm perm}#1}
\def\eikx{{\bigl\langle \prod_{j=1}^4 {\rm e}^{i k^j\cdot x^j}\bigr\rangle}}
\def\ImOmega{\Im\Omega}
\def\lalb#1{(\l\g^{#1}\lb)}
\def\Im{\mathop{{\rm Im}}} 
\def\sfrac#1/#2{\kern.1em\raise.5ex\hbox{\the\scriptfont0 #1}%
\kern-.1em/\kern-.15em\lower.25ex\hbox{\the\scriptfont0 #2}}

\def\textbf#1{{\bf #1}}
\def\paragraph#1{\medskip\noindent{\it #1.} }

\font\tenshuffle=shuffle10 \font\sevenshuffle=shuffle7 \font\fiveshuffle=shuffle7 at 5pt
\def\shuffle{{%
\def\Dshuffle{\mathbin{\hbox{\tenshuffle\char'001}}}%
\def\Sshuffle{\mathbin{\hbox{\sevenshuffle\char'001}}}%
\def\SSshuffle{\mathbin{\hbox{\fiveshuffle\char'001}}}%
\mathchoice{\Dshuffle}{\Dshuffle}{\Sshuffle}{\SSshuffle}}}

\font\tenwedge=stmary10 \font\sevenwedge=stmary7 \font\fivewedge=stmary5
\def\owedge{%
\def\Dowedge{\mathbin{\hbox{\tenwedge\char"3F}}}%
\def\Sowedge{\mathbin{\hbox{\sevenwedge\char"3F}}}%
\def\SSowedge{\mathbin{\hbox{\fivewedge\char"3F}}}%
\mathchoice{\Dowedge}{\Dowedge}{\Sowedge}{\SSowedge}}

\def\qed{\hbox{\hskip 3pt
\vbox{\hrule\hbox to 7pt{\vrule height 7pt\hfill\vrule}
\hrule}}\hskip3pt}

\overfullrule=0pt\relax

\frenchspacing

\def\checkdef#1#2#{\harvcheckdefaux#1{#2}}
\def\harvcheckdefaux#1#2#3{%
\ifx\UndeFined#1%
  \def#1#2{#3}%
\else
  \immediate\write16{*** BUG ***: the label \string#1 is already defined ***}%
\fi}
\newread\instream
\def\openlabels{
\openin\instream= label.defs
\ifeof\instream\message{No labels in advance yet. Wait till next pass.}
\else\closein\instream \input label.defs
\fi}

\openin\instream= label.defs
\ifeof\instream\message{No labels in advance yet. Wait till next pass.}
\else\closein\instream \input label.defs
\fi
\writedefs

\def\arXiv:#1].{\hepthStrip#1 \nil}
\def\hepthStrip#1 #2\nil{\href{http://arxiv.org/abs/#1}{arXiv:#1 #2\unskip}].}

\font\frakfont=eufm10 at 10pt
\def\ce{\mathord{\hbox{\frakfont e}}}
\def\cf{\mathord{\hbox{\frakfont f}}}
\def\cm{\mathord{\hbox{\frakfont M}}}

\def\harvrefwarning#1{%
  \immediate\write16{Harvmac: unresolved reference \string#1; rerun TeX.}}
\def\harvrefcheck#1#2{%
  \ifx#1\harvrefundefined
    \harvrefwarning#1#2%
  \else\ifx#1\relax
    \harvrefwarning#1#2%
  \else#1\fi\fi}
\def\eqref#1{\harvrefcheck#1{(??)}}
\def\tabref#1{\harvrefcheck#1{Table~??}}
\def\secref#1{\harvrefcheck#1{??}}
\def\figref#1{\harvrefcheck#1{fig.~??}}
\def\eqaref#1#2{%
  \ifx#1\harvrefundefined
    \harvrefwarning#1(??#2)%
  \else\ifx#1\relax
    \harvrefwarning#1(??#2)%
  \else#1{#2}\fi\fi}

\def\harvdeclare#1#2{%
  \ifx#1\harvrefundefined\gdef#1{#2}%
  \else\ifx#1\relax\gdef#1{#2}\fi\fi}
\def\forwardeq#1{\harvdeclare#1{(??\harvrefwarning#1)}}
\def\forwardtable#1{\harvdeclare#1{\harvrefwarning#1Table~??}}
\def\forwardsection#1{\harvdeclare#1{\harvrefwarning#1??}}
\def\forwardfigure#1{\harvdeclare#1{\harvrefwarning#1fig.~??}}
\def\forwardeqa#1{%
  \ifx#1\harvrefundefined
    \gdef#1##1{(??##1\harvrefwarning#1)}%
  \else\ifx#1\relax
    \gdef#1##1{(??##1\harvrefwarning#1)}%
  \fi\fi}
\def\harvforwardstop{\harvforwardstop}
\def\harvforwardlist#1#2{%
  \begingroup\let\harvdeclareone#1%
  \harvforwardnext#2\harvforwardstop\endgroup}
\def\harvforwardnext#1{%
  \ifx#1\harvforwardstop
    \let\harvforwardcontinue\relax
  \else
    \harvdeclareone#1\let\harvforwardcontinue\harvforwardnext
  \fi\harvforwardcontinue}
\def\forwardeqs#1{\harvforwardlist\forwardeq{#1}}
\def\forwardeqas#1{\harvforwardlist\forwardeqa{#1}}
\def\forwardtables#1{\harvforwardlist\forwardtable{#1}}
\def\forwardsections#1{\harvforwardlist\forwardsection{#1}}
\def\forwardfigures#1{\harvforwardlist\forwardfigure{#1}}


\newcount\harvtableno
\newread\harvtablein
\newwrite\harvtableout

\def\harvtablelabel#1#2{%
  \xdef#1{Table\noexpand~\noexpand\hyperref{}{table}{#2}{#2}}}

\openin\harvtablein=\jobname.tables
\ifeof\harvtablein
  \closein\harvtablein
\else
  \closein\harvtablein
  \input \jobname.tables\relax
\fi
\immediate\openout\harvtableout=\jobname.tables

\def\tabref#1{%
  \ifx#1\harvtableundefined
    \message{Undefined table reference \string#1; rerun TeX.}%
    Table~??%
  \else #1\fi}

\long\def\harvtable#1#2#3#4{%
  \par\begingroup
  \global\advance\harvtableno by1
  \edef\harvcurrenttable{\the\harvtableno}%
  \harvtablelabel#2{\harvcurrenttable}%
  \immediate\write\harvtableout{%
    \string\harvtablelabel\string#2{\harvcurrenttable}}%
  #1%
  \centerline{\vbox{#3}}%
  \medskip
  {\baselineskip12pt\ninepoint\noindent\narrower
   {\bf\hyperdef\hypernoname{table}{\harvcurrenttable}%
     {Table~\harvcurrenttable.}}\ #4\par}%
  \endinsert
  \endgroup}

\long\def\toptable#1#2#3{\harvtable\topinsert#1{#2}{#3}}
\long\def\midtable#1#2#3{\harvtable\midinsert#1{#2}{#3}}

\input harvmac-linkstyle.tex

\def\cdelta{{\widehat\delta}}
\def\so{{\frak so}}\def\SO{{\rm SO}}\def\irrep#1{{\bf#1}}
\def\Spin{{\rm Spin}}
\def\NSNS{{\rm NS\hbox{--}NS}}
\def\RR{{\rm R\hbox{--}R}}
\def\symtwo{{\rm Sym}^2}
\def\mathsf#1{{\rm #1}}\def\SUS{{\rm S}}

\title Type IIB charge operators on pure spinor BRST cohomology

\author Carlos R. Mafra\email{{}}{c.r.mafra@soton.ac.uk}

\address
Mathematical Sciences and STAG Research Centre, University of Southampton,
Highfield, Southampton, SO17 1BJ, UK

\abstract
We construct a momentum-dependent $U(1)$ charge operator
for the type IIB superstring in terms of the left- and
right-moving spacetime supersymmetry charges of the
pure spinor formalism.
The operator commutes with the BRST charge and is
well defined on the cohomology of both massless
and massive states.
Starting from the superspace equations of motion, we derive the
covariant action of the charge operator and its square on tensor
products of open-string polarizations at the massless and first
massive levels. In the massless case we recover the charges
of the complete type IIB supermultiplet and determine the relative
phases of the NS--NS and R--R components of the charge eigenstates.
We check the relative normalizations against type IIB supergravity
and verify the corresponding $U(1)$ Ward identities by explicit
three-point amplitude calculations.

\Date{December 2026}

\lref\hansenI{
	M.S.~Costa, T.~Hansen, J.~Penedones and E.~Trevisani,
	``Projectors and seed conformal blocks for traceless mixed-symmetry tensors,''
	JHEP \textbf{07}, 018 (2016)
	[\arXiv:1603.05551 [hep-th]].
}
\lref\hansenII{
	M.S.~Costa and T.~Hansen,
	``Conformal correlators of mixed-symmetry tensors,''
	JHEP \textbf{02}, 151 (2015)
	[\arXiv:1411.7351 [hep-th]].
}

\lref\BandosII{
	I.~Bandos,
	``Spinor frame formalism for amplitudes and constrained superamplitudes of 10D SYM and 11D supergravity,''
	JHEP \textbf{11}, 017 (2018)
	[\arXiv:1711.00914 [hep-th]].
}

\lref\BandosPS{
	I.~A.~Bandos,
	``On Pure Spinor Formalism for Quantum Superstring and Spinor Moving Frame,''
	Class. Quant. Grav. \textbf{30}, 235011 (2013)
	[\arXiv:1207.7300 [hep-th]].
}

\lref\SchwarzCovariant{
	J.H.~Schwarz,
	``Covariant Field Equations of Chiral N=2 D=10 Supergravity,''
	Nucl. Phys. B \textbf{226}, 269 (1983)
}
\lref\GreenInter{
	M.B.~Green,
	``Interconnections between type II superstrings, M theory and N=4 supersymmetric Yang-Mills,''
	Lect. Notes Phys. \textbf{525}, 22 (1999)
	[\arXiv:hep-th/9903124 [hep-th]].
}

\lref\siegel{
	W.~Siegel,
	``Classical Superstring Mechanics,''
	Nucl.\ Phys.\  {\bf B263}, 93 (1986).
}

\lref\SchwarzSL{
    J.~H.~Schwarz,
    ``An $SL(2,{\bf Z})$ multiplet of type IIB superstrings,''
    Phys.\ Lett.\ B {\bf 360}, 13--18 (1995),
    Erratum: Phys.\ Lett.\ B {\bf 364}, 252 (1995)
    [\arXiv:hep-th/9508143].
}

\lref\PolchinskiI{
	J.~Polchinski,
	``String Theory,'' Vol.~I
	Cambridge University Press (1998).
}

\lref\Sakurai{
J.J.~Sakurai, {\it Modern Quantum Mechanics}, revised edition,
edited by S.F.~Tuan (Addison-Wesley, 1994).
}

\lref\BerkovitsCohomology{
	N.~Berkovits,
	``Cohomology in the pure spinor formalism for the superstring,''
	JHEP {\bf 09}, 046 (2000)
	[\arXiv:hep-th/0006003].
}

\lref\AisakaKazama{
	Y.~Aisaka and Y.~Kazama,
	``A new first class algebra, homological perturbation
	and extension of pure spinor formalism for superstring,''
	JHEP {\bf 02}, 017 (2003)
	[\arXiv:hep-th/0212316].
}

\lref\HarnadBC{
	J.P.~Harnad and S.~Shnider,
  	``Constraints And Field Equations For Ten-dimensional Superyang-mills Theory,''
	Commun.\ Math.\ Phys.\  {\bf 106}, 183 (1986).
}

\lref\HPPV{
	S.~M.~Harrison, N.~M.~Paquette,
	D.~Persson and R.~Volpato,
	``BPS Algebras in 2D String Theory,''
	Annales Henri Poincare {\bf 23}, 3667--3752 (2022)
	[\arXiv:2107.03507].
}

\lref\BCJgauge{
	S.~Lee, C.~R.~Mafra and O.~Schlotterer,
	``Non-linear gauge transformations in $D=10$ SYM theory and the BCJ duality,''
	JHEP {\bf 03}, 090 (2016)
	[\arXiv:1510.08843 [hep-th]].
}

\lref\Nahm{
	W.~Nahm,
	``Supersymmetries and their representations,''
	Nucl. Phys. B {\bf 135}, 149--166 (1978).
}

\lref\dhokerfiveI{
	E.~D'Hoker, C.~R.~Mafra, B.~Pioline and O.~Schlotterer,
	``Two-loop superstring five-point amplitudes. Part I. Construction via chiral splitting and pure spinors,''
	JHEP {\bf 08}, 135 (2020)
	[\arXiv:2006.05270 [hep-th]].
}

\lref\dhokerfiveII{
	E.~D'Hoker, C.~R.~Mafra, B.~Pioline and O.~Schlotterer,
	``Two-loop superstring five-point amplitudes. Part II. Low energy expansion and S-duality,''
	JHEP {\bf 02}, 139 (2021)
	[\arXiv:2008.08687 [hep-th]].
}

\lref\humbertofive{
	H.~Gomez, C.~R.~Mafra and O.~Schlotterer,
	``Two-loop superstring five-point amplitude and $S$-duality,''
	Phys. Rev. D {\bf 93}, 045030 (2016)
	[\arXiv:1504.02759 [hep-th]].
}

\lref\psf{
	N.~Berkovits,
	``Super-Poincar\'e covariant quantization of the superstring,''
	JHEP {\bf 04}, 018 (2000)
	[\arXiv:hep-th/0001035].
}

\lref\wittentwistor{
	E.~Witten,
	``Twistor-like transform in ten dimensions,''
	Nucl. Phys. B {\bf 266}, 245--264 (1986).
}
\lref\SiegelYI{
	W.Siegel,
	``Superfields in Higher Dimensional Space-time,''
	Phys. Lett.B {\bf 80}, 220~(1979)
}

\lref\PSreview{
	N.~Berkovits and C.~R.~Mafra,
	``Pure spinor formulation of the superstring and its applications,''
	in Handbook of Quantum Gravity, eds. C.~Bambi, L.~Modesto and I.~L.~Shapiro (Springer, 2024)
	[\arXiv:2210.10510 [hep-th]].
}

\lref\Boelsmassive{
	R.~H.~Boels,
	``Three particle superstring amplitudes with massive legs,''
	JHEP {\bf 06}, 026 (2012)
	[\arXiv:1201.2655 [hep-th]].
}

\lref\BoelsMRV{
	R.~H.~Boels,
	``Maximal R-symmetry violating amplitudes in type IIB superstring theory,''
	Phys. Rev. Lett. {\bf 109}, 081602 (2012)
	[\arXiv:1204.4208 [hep-th]].
}

\lref\BBMScharges{
	N.~Beisert, M.~Bianchi, J.~F.~Morales and H.~Samtleben,
	``On the spectrum of AdS/CFT beyond supergravity,''
	JHEP {\bf 02}, 001 (2004)
	[\arXiv:hep-th/0310292].
}

\lref\BarsClifford{
	I.~Bars,
	``Stringy evidence for D=11 structure in strongly coupled type-IIA superstring,''
	Phys. Rev. D {\bf 52}, 3567--3575 (1995)
	[\arXiv:hep-th/9503228].
}

\lref\GreenMafraSchlotterer{
	M.~B.~Green, C.~R.~Mafra and O.~Schlotterer,
	``Multiparticle one-loop amplitudes and S-duality in closed superstring theory,''
	JHEP {\bf 10}, 188 (2013)
	[\arXiv:1307.3534 [hep-th]].
}

\lref\massiveoneloop{
	C.~R.~Mafra,
	``The massive one-loop four-point string amplitude in pure spinor superspace,''
	JHEP {\bf 03}, 145 (2026)
	[\arXiv:2508.09930 [hep-th]].
}

\lref\GreenWenmodular{
	M.~B.~Green and C.~Wen,
	``Modular forms and $SL(2,{\bf Z})$-covariance of type IIB superstring theory,''
	JHEP {\bf 06}, 087 (2019)
	[\arXiv:1904.13394 [hep-th]].
}

\lref\GreenSethi{
	M.~B.~Green and S.~Sethi,
	``Supersymmetry constraints on type IIB supergravity,''
	Phys.\ Rev.\ D {\bf 59}, 046006 (1999)
	[\arXiv:hep-th/9808061].
}

\lref\SchwarzWest{
	J.~H.~Schwarz and P.~C.~West,
	``Symmetries and transformations of chiral $N=2$, $D=10$ supergravity,''
	Phys. Lett. B {\bf 126}, 301--304 (1983).
}

\lref\BV{
	N.~Berkovits and B.~C.~Vallilo,
	``Consistency of super-Poincar\'e covariant superstring tree amplitudes,''
	JHEP {\bf 07}, 015 (2000)
	[\arXiv:hep-th/0004171].
}

\lref\DoubleSUSY{
	A.~Anastasiou, L.~Borsten, M.~J.~Hughes and S.~Nagy,
	``Global symmetries of Yang--Mills squared in various dimensions,''
	JHEP {\bf 01}, 148 (2016)
	[\arXiv:1502.05359 [hep-th]].
}

\lref\CKVeom{
	S.~Chakrabarti, S.~P.~Kashyap and M.~Verma,
	``Theta expansion of first massive vertex operator in pure spinor,''
	JHEP {\bf 01}, 019 (2018)
	[\arXiv:1706.01196 [hep-th]].
}

\lref\PScohom{
	N.~Berkovits and N.~Nekrasov,
	``The character of pure spinors,''
	Lett. Math. Phys. {\bf 74}, 75--109 (2005)
	[\arXiv:hep-th/0503075].
}

\lref\CompanionAmp{
	C.R.~Mafra,
	``Massive amplitude relations in type IIB superstring theory,''
	[\arXiv:2612.31340 [hep-th]].
}

\lref\ICTP{
	N.~Berkovits,
	``ICTP lectures on covariant quantization of the superstring,''
	ICTP Lect. Notes Ser. {\bf 13}, 57--107 (2003)
	[\arXiv:hep-th/0209059].
}

\lref\MafraSchlottererReview{
	C.~R.~Mafra and O.~Schlotterer,
	``Tree-level amplitudes from the pure spinor superstring,''
	Phys. Rept. {\bf 1020}, 1--162 (2023)
	[\arXiv:2210.14241 [hep-th]].
}

\listtoc
\writetoc
\expandafter\def\csname secn@m\endcsname{0}
\newnewsec\introsec Introduction

The pure spinor formalism \psf\ provides a description of
superstring scattering amplitudes in terms of ten-dimensional
superfields, with manifest spacetime supersymmetry. In type IIB
superstring theory, the $U(1)$ charges of the external states
also play an important role in the relations between amplitudes
at different orders in perturbation theory
\refs{\GreenMafraSchlotterer,\GreenWenmodular,\humbertofive,\dhokerfiveI,\dhokerfiveII}.
However, these charges are not manifest in the tensor products
of open-string polarizations used to construct the closed-string
states. This becomes particularly relevant at the massive levels:
although the charge spectrum is known from representation theory
\refs{\BBMScharges,\Boelsmassive,\BoelsMRV}, the same little-group
representation can occur more than once, and its representation dimension
alone does not distinguish polarizations of different charge.
An example of this difficulty arises in the four-point kinematic
identities of \massiveoneloop, which select particular linear
combinations of the different embeddings of a massive polarization (see \CompanionAmp\ for more
details).
How can we determine the charges of these polarizations directly
in the pure spinor formalism?

The type IIB supersymmetry algebra is invariant under
${\rm SO}(2)$ rotations of its two spacetime supersymmetry
charges, as already observed by Nahm \Nahm\ in the discussion preceding his equation~(106).
In type IIB supergravity this symmetry is
related to the $SU(1,1)/U(1)$ scalar coset structure identified
by Schwarz and West \SchwarzWest. It is important to distinguish
the assignment of charges to physical states from the conservation
of these charges in scattering amplitudes. Although the continuous
$U(1)$ is not a symmetry of the full string S-matrix, its charges
can still be assigned to the external states. For example, the
five-point amplitude involving four gravitons and one dilaton
receives contributions from total charges $\pm2$ and is nonvanishing
in string theory \refs{\GreenMafraSchlotterer,\GreenWenmodular}.

The construction of generators of internal symmetries as
bilinears in the supersymmetry charges goes back to Nahm
\Nahm. In particular, equations (80)--(82) of that work
give an explicit realization of these generators on the
fundamental Clifford multiplet. As discussed in section~\propsec,
the specialization of his equation (82) to the type IIB
${\rm SO}(2)$ symmetry gives $g=2iq$ in Nahm's anti-Hermitian
conventions, corresponding to the Hermitian generator $2q$
in ours.

A related construction appears in the work of Anastasiou,
Borsten, Hughes and Nagy \DoubleSUSY\ on the symmetries
of supergravity theories obtained from tensor products
of Yang--Mills multiplets. In particular, equations
(2.24)--(2.30) of \DoubleSUSY\ illustrate how products
of the left- and right-moving supersymmetry charges,
with the momentum-dependent spinor-helicity factors
removed, generate rotations mixing the gravitini of
four-dimensional $N=8$ supergravity. They also discuss
the extension of this construction to higher dimensions.

In this paper we construct a momentum-dependent $U(1)$ charge
operator for the type IIB superstring in terms of the left- and
right-moving spacetime supersymmetry charges of the pure spinor
formalism. We contract their graded tensor product with a momentum
bispinor so as to obtain a Lorentz-scalar operator that generates
the rotations of the two supersymmetry charges. The construction
applies to both massless and massive string states, and the charge
operator commutes with the BRST charge. Its action on a physical state is therefore independent of the
choice of vertex representative, up to BRST-exact terms.

\paragraph{Conventions} Repeated spacetime vector indices appearing twice
in a monomial are summed with the spacetime metric understood, irrespective
of their position.
We use $s_{ij}=k_i\cdot k_j$, all momenta incoming, and
$\p_m=ik_m$ on a plane wave.
We use the metric
$\eta^{mn}={\rm diag}(-1,1,\ldots,1)$. Moreover,
$M^2=1/\ap$ at the first massive
level.
Antisymmetrizations of tensor and gamma indices have unit weight.
Our explicit choice of gamma
matrices is given in appendix~\hyperref{}{appendix}{A}{\gammaapp}.

\newnewsec\opsection From worldsheet supersymmetry to the $U(1)$ charge operator

\newsubsec\optheta Spacetime supersymmetry on BRST cohomology

The superspace covariant derivative $D_\a$ and the spacetime
supersymmetry generator $S_\a$ are given by
\eqn\opder{
 D_\alpha=\partial_\alpha
 +{1\over2}(\gamma^m\theta)_\alpha\partial_m,\qquad
 \SUS_\alpha=\partial_\alpha
 -{1\over2}(\gamma^m\theta)_\alpha\partial_m.
}
The pure spinor BRST charge
\eqn\opbrst{
 Q=\oint\lambda^\alpha d_\alpha
}
acts on superfields as $Q=\lambda^\alpha D_\alpha$.
The anticommutation relations of the superspace
differential operators are
\eqn\opanticomm{
 \{D_\alpha,D_\beta\}
 =\gamma^m_{\alpha\beta}\partial_m,\qquad
 \{\SUS_\alpha,\SUS_\beta\}
 =-\gamma^m_{\alpha\beta}\partial_m,\qquad
 \{D_\alpha,\SUS_\beta\}=0.
}
In particular, the last equation implies that
\eqn\opsusybrst{
 \{Q,\SUS_\alpha\}=0
}
on superfields.
Spacetime supersymmetry therefore preserves BRST
closure and maps BRST-exact superfields into
BRST-exact superfields.

In the worldsheet theory the spacetime supersymmetry generator
is realized by \refs{\BV,\siegel}
\eqn\opcurr{
 \SUS_\alpha=\oint dz\left(
 p_\alpha+{1\over2}(\gamma^m\theta)_\alpha\partial x_m
 +{1\over24}(\gamma^m\theta)_\alpha
                  (\theta\gamma_m\partial\theta)\right).
}
With $x^m(z)x^n(w)\sim-\eta^{mn}\log(z-w)$,
the action of this generator on a superfield is $\SUS_\alpha$
in \opder. Since the
worldsheet operators $\Pi^m,d_\alpha,N_{mn},\partial\theta^\alpha$
and $\lambda^\alpha$ are invariant under \opcurr, the action of the spacetime supersymmetry
generator on massless and
massive vertices is obtained by acting with $\SUS_\alpha$
on their coefficient superfields.
In the closed string there is one such supersymmetry charge in each chiral
sector. These are the spacetime supersymmetry generators
from which we will construct the charge operator $q$.

The anticommutator of two supersymmetry generators
is proportional to the zero mode of $\partial X_m$,
\eqn\opworldsheetalgebra{
 \{\SUS_\alpha,\SUS_\beta\}
 =\gamma^m_{\alpha\beta}\oint dz\,\partial X_m.
}
When acting on a vertex of definite momentum $k_m$,
the OPE
\eqn\opmomentumope{
 \partial X_m(z)e^{ik\cdot X(w)}
 \sim-{ik_m\over z-w}e^{ik\cdot X(w)}
}
implies that
\eqn\opmomentumaction{
 \{\SUS_\alpha,\SUS_\beta\}V(k)
 =-ik_m\gamma^m_{\alpha\beta}V(k),
}
in agreement with the superspace algebra
\opanticomm.
This relation holds at every mass level since
the zero mode of $\partial X_m$ measures the
momentum of the vertex independently of its
oscillator content.

We denote the spacetime supersymmetry generators in the two
chiral sectors by $\SUS_\alpha^I$, with $I=L,R$.
On the closed-string state space they act as
$\SUS^L_\alpha\otimes1$ and $1\otimes\SUS^R_\alpha$.
Throughout this paper tensor products of operators are graded:
for homogeneous operators $A,B,C,D$ and states $u,v$,
\eqnn\optensorrules
$$\eqalignno{
 (A\otimes B)(u\otimes v)&=(-1)^{|B||u|}(Au)\otimes(Bv),
 &\optensorrules\cr
 (A\otimes B)(C\otimes D)&=(-1)^{|B||C|}AC\otimes BD.\cr
}$$
Here the vertical bars denote Grassmann parity, and $1$ denotes
an identity operator on the indicated sector.
Since the chiral supersymmetry generators are odd, these rules imply
\eqn\opsusytensor{
 \{\SUS^L_\alpha\otimes1,1\otimes\SUS^R_\beta\}=0.
}
The tensor-product symbol will be retained to specify which sector
an operator acts on.

\newsubsec\opcov The $U(1)$ charge from fermionic oscillators

To combine the left- and right-moving supersymmetry generators
into fermionic creation and annihilation operators, we first
bring the algebra \opmomentumaction\ to the canonical form of
a Clifford algebra. The number of independent generators in
each chiral sector is determined by the rank of the momentum
bispinor. Writing \opmomentumaction\ as
\eqn\opalg{
 \{\SUS_\alpha^I,\SUS_\beta^I\}=-iB_{\alpha\beta}(k),\qquad
 B_{\alpha\beta}(k)=k_m\gamma^m_{\alpha\beta}
 \qquad(\hbox{no sum on }I),
}
we can read off the rank in the basis of appendix~\hyperref{}{appendix}{A}{\gammaapp}.
For $k^m=(M,0,\ldots,0)$ we have $B=M{\bf1}_{16}$.
For $k^m=(E,0,\ldots,0,E)$ we have
$B_{\a\b}=-E(\gamma^0_{\a\b}-\gamma^9_{\a\b})={\rm diag}(2E{\bf1}_8,0)$
by \gammapmexp.
Thus at positive energy $B$ is positive
semidefinite and \ICTP
\eqn\oprank{
 d={\rm rank}\,B=\cases{16&for massive states,\cr
                         8&for massless states.\cr}
}
We can therefore choose a real bosonic spinor frame
$u_a{}^\alpha$ satisfying \refs{\BandosPS,\BandosII}
\eqn\opframe{
 u_a{}^\alpha B_{\alpha\beta}u_b{}^\beta=\delta_{ab},
 \qquad a,b=1,\ldots,d.
}
In the massive rest frame we can take
$u_a{}^\alpha=M^{-1/2}\delta_a{}^\alpha$. In the massless
frame above we take $u_a{}^\alpha=(2E)^{-1/2}\delta_a{}^\alpha$
with $a$ restricted to the first eight components.

Defining
\eqn\opgamma{
 \Gamma_a^I=\sqrt2\,e^{i\pi/4}u_a{}^\alpha\SUS_\alpha^I,
 \qquad a=1,\ldots,d,\qquad I=L,R,
}
we obtain from \opalg\ and \opframe\ the Clifford algebra
\eqn\opclifford{
 \{\Gamma_a^I,\Gamma_b^I\}=2\delta_{ab}
 \qquad(\hbox{no sum on }I),
}
with $\{\Gamma_a^L\otimes1,1\otimes\Gamma_b^R\}=0$ by
\opsusytensor.

We can now define the fermionic creation and annihilation
operators for both massive and massless states,
\eqn\opnumber{
a_a^\dagger ={1\over2}(\Gamma_a^L\otimes1+i\,1\otimes\Gamma_a^R),\qquad
a_a={1\over2}(\Gamma_a^L\otimes1-i\,1\otimes\Gamma_a^R).
}
It follows from \opclifford\ that
\eqn\oposcillatoralg{
 \{a_a,a_b^\dagger\}=\delta_{ab},\qquad
 \{a_a,a_b\}=\{a_a^\dagger,a_b^\dagger\}=0.
}
In terms of the fermionic occupation-number operator
\eqn\opoccupation{
 N=\sum_{a=1}^d a_a^\dagger a_a,
}
we define the charge operator by
\eqn\opchargenumber{
 q={1\over2}\left(N-{d\over2}(1\otimes1)\right).
}
Since $[N,a_b^\dagger]=a_b^\dagger$ by \oposcillatoralg,
each creation operator raises the charge by half a unit.
The constant term centers the charge spectrum on zero,
so that $q=(N-8)/2$ for massive states and $q=(N-4)/2$
for massless states \refs{\SchwarzWest,\SchwarzCovariant,\GreenInter,\GreenWenmodular}.
Using the identity
\eqn\opoccupationidentity{
 a_a^\dagger a_a
 ={1\over2}(1\otimes1)-{i\over2}\Gamma_a^L\otimes\Gamma_a^R
 \qquad(\hbox{no sum}),
}
we obtain the charge
\eqn\opphysical{
 q=-{i\over4}\sum_{a=1}^d
 \Gamma_a^L\otimes\Gamma_a^R,
}
satisfying
\eqn\qGammas{
[q,\Gamma_a^L\otimes1]={i\over2}(1\otimes\Gamma_a^R),\qquad
[q,1\otimes\Gamma_a^R]=-{i\over2}(\Gamma_a^L\otimes1).
}
The charge operator is Hermitian on the physical state space.

\newsubsec\covform Covariant $U(1)$ charges

To express \opphysical\ in terms of the original supersymmetry
generators, we substitute \opgamma\ and obtain
\eqn\opframecharge{
 q(k)={1\over2}\left(\sum_{a=1}^d u_a{}^\alpha u_a{}^\beta\right)
 \SUS_\alpha^L\otimes\SUS_\beta^R.
}
From the defining property \opframe\ we get $u_a{}^\alpha B_{\alpha\beta}u_a{}^\beta=1$
and therefore,
\eqn\solvethis{
\Big(\sum_{a=1}^d u_a{}^\a u_a{}^\b\Big)B_{\a\b} = d.
}
For massive states we have $k^2=-M^2$, $d=16$ while for massless states $k^2=0$ and $d=8$.
A convenient choice of spinor frames gives
\eqnn\masssol
$$\eqalignno{
\Big(\sum_{a=1}^{16} u_a{}^\a u_a{}^\b\Big) &= -{1\over M^2}k^m
\g_m^{\a\b},\qquad\hskip0.85cm\hbox{(massive)}&\masssol\cr
\Big(\sum_{a=1}^{8} u_a{}^\a u_a{}^\b\Big) &= {1\over 2(k\cdot n)}n^m
\g_m^{\a\b},\qquad\hbox{(massless)}
}$$
where $n^m$ is an auxiliary vector such that $k\cdot n\neq0$ and $n^2=0$. Indeed,
\eqnn\steps
$$\thickmuskip=3mu \medmuskip=2mu \eqalignno{
\Big(\sum_{a=1}^{16} u_a{}^\a u_a{}^\b\Big)B_{\a\b} &= \Big(-{1\over M^2}k^m
\g_m^{\a\b}\Big)(k_n\g^n_{\a\b}) = -16{(k\cdot k)\over M^2} = 16,\quad\hbox{(massive)}&\steps\cr
\Big(\sum_{a=1}^{8} u_a{}^\a u_a{}^\b\Big)B_{\a\b} &= \Big({1\over 2(k\cdot n)}n^m
\g_m^{\a\b}\Big)(k_n\g^n_{\a\b}) ={16\over 2}{(k\cdot n)\over (k\cdot n)}= 8,\;\hbox{(massless)}
}$$
where we used $B_{\a\b}=k_m\g^m_{\a\b}$ and $\tr(\g^m\g^n)=16\eta^{mn}$.

It follows that the covariant forms of the $U(1)$ charge are given by
\eqnn\opcontract
\eqnn\opnull
$$\eqalignno{
 q(k)&=-{1\over2 M^2}k^m\gamma_m^{\a\b}
 \SUS^L_\alpha\otimes\SUS^R_\b,\qquad\hbox{(massive)} &\opcontract\cr
 q_n(k)&={1\over4k\cdot n}n^m\gamma_m^{\a\b}
 \SUS^L_\alpha\otimes\SUS^R_\b.\qquad\hbox{(massless)} &\opnull\cr
}$$
In appendix~\hyperref{}{appendix}{B}{\nullapp}\
we show directly from the linearized SYM equations of
motion that its action on physical BRST cohomology is
independent of the auxiliary vector $n^m$.

\newsubsec\propsec The charge on physical states and left--right exchange

\paragraph{Action on BRST cohomology} We now show that the charge operator defines an
operation on BRST cohomology, independently of the
choice of vertex representative.
The closed-string BRST operator on the graded tensor product
is given by (see section 3.2 of \HPPV)
\eqn\opclbrst{
 Q_{\rm cl}=Q_L\otimes1+1\otimes Q_R.
}
Its action follows from \optensorrules,
\eqn\opbrsttensor{
 Q_{\rm cl}(u_L\otimes u_R)
 =(Q_Lu_L)\otimes u_R
 +(-1)^{|u_L|}u_L\otimes(Q_Ru_R),
}
where $|u_L|$ denotes the Grassmann parity of the left vertex
representative, not necessarily the spacetime fermion parity of
its polarization. The charge operator acts on the same tensor product
through the rule
\eqn\opsusytensoraction{
 (\SUS^L_\alpha\otimes \SUS^R_\beta)(u_L\otimes u_R)
 =(-1)^{|u_L|}(\SUS^L_\alpha u_L)\otimes(\SUS^R_\beta u_R).
}
In each chiral sector the spacetime supersymmetry generator
anticommutes with the BRST charge,
\eqn\opclbrstsusy{
 \{Q_L,\SUS^L_\alpha\}=0,\qquad \{Q_R,\SUS^R_\beta\}=0.
}
Since both BRST and supersymmetry generators are odd, the
composition rule in \optensorrules\ gives
\eqnn\opbrstproduct
$$\eqalignno{
 [Q_{\rm cl},\SUS^L_\alpha\otimes \SUS^R_\beta]
 &=\{Q_L,\SUS^L_\alpha\}\otimes \SUS^R_\beta
 -\SUS^L_\alpha\otimes\{Q_R,\SUS^R_\beta\}
 &\opbrstproduct\cr
 &=0.\cr
}$$
It therefore follows from \opcontract\ and \opnull\ that
the charge operator commutes with the closed-string
BRST operator for both massive and massless states.
Writing $q(k)$ for either operator, we have
\eqn\opbrstcharge{
 \boxeqn{[Q_{\rm cl},q(k)]=0.}
}
This equation implies that the charge operator
preserves the BRST cohomology structure.
Indeed, if $V$ is a BRST-closed vertex, then
\eqn\opchargeclosed{
 Q_{\rm cl}(qV)=q(Q_{\rm cl}V)=0.
}
Moreover, two BRST-equivalent vertices
$V$ and $V'=V+Q_{\rm cl}\Lambda$ are mapped into
BRST-equivalent vertices,
\eqn\opchargeexact{
 qV'=qV+Q_{\rm cl}(q\Lambda).
}
Consequently, the charge operator induces a
well-defined map on the BRST cohomology.

It is important that the two supersymmetry generators
in \opcontract\ or \opnull\ act on the same external vertex,
whose momentum enters the definition of the charge
operator.
For an amplitude involving $n$ external states
the total charge operator is therefore
\eqn\optotalcharge{
 q_{\rm tot}=\sum_{i=1}^n q_i,\qquad
 q_i=1^{\otimes(i-1)}\otimes q(k_i)\otimes1^{\otimes(n-i)}.
}
Each factor here represents the entire closed-string state space
of one external leg. The operator $q_i$ is even, so its action
introduces no additional sign from the preceding legs.
The total charge is not obtained by substituting the total spacetime
supersymmetry generators into \opcontract\ or \opnull. Such a substitution would
introduce products of supersymmetry generators acting on
different external legs. Moreover, momentum conservation
sets the total momentum to zero, where neither expression
is defined.

\paragraph{Hermiticity of the charge operator}
Motivated by the equivalence of the pure spinor BRST
cohomology with the physical spectrum of the light-cone
Green--Schwarz formalism \BerkovitsCohomology, we assume
that Hermitian conjugation acts on the spacetime
supersymmetry generators by a common phase,
\eqn\opadjointphase{
 (\SUS_\alpha^I)^\dagger=c\SUS_\alpha^I,
 \qquad |c|=1,\qquad I=L,R.
}
The phase $c$ is fixed by the supersymmetry algebra
and the positivity of the physical inner product.
Indeed, taking the Hermitian conjugate of \opalg\
at real momenta gives
\eqn\opadjointconstraint{
 -ic^2 B_{\alpha\beta}=iB_{\alpha\beta},
 \qquad\hbox{implying}\qquad c=\pm i.
}
To distinguish between the two possibilities, consider
a real commuting spinor $v^\alpha$ and a physical state
$|\psi\rangle$ in either chiral sector. Using \opalg\
we obtain
\eqnn\oppositivity
$$\eqalignno{
 \big\Vert v^\alpha\SUS_\alpha^I|\psi\rangle\big\Vert^2
 &=c\,v^\alpha v^\beta
 \langle\psi|\SUS_\alpha^I\SUS_\beta^I|\psi\rangle
 &\oppositivity\cr
 &={c\over2}v^\alpha v^\beta
 \langle\psi|\{\SUS_\alpha^I,\SUS_\beta^I\}|\psi\rangle\cr
 &=-{ic\over2}v^\alpha B_{\alpha\beta}v^\beta
 \langle\psi|\psi\rangle.\cr
}$$
Since $B_{\alpha\beta}$ is positive semidefinite
at positive energy, both for massive and massless
states, positivity of the norm selects $c=i$.
We therefore have\foot{
At the formal level, this property is consistent with the
worldsheet realization \opcurr. In a real gamma-matrix
basis, consider the conjugation rules
$p_{\alpha,n}^\dagger=ip_{\alpha,-n}$,
$(\theta^\alpha_n)^\dagger=-i\theta^\alpha_{-n}$
and $j_n^{m\dagger}=-j^m_{-n}$, where $j_n^m$ denotes
the modes of $\partial x^m$ \PolchinskiI.
These rules are compatible with the free-field oscillator
algebra
$\{p_{\alpha,r},\theta^\beta_s\}
=\delta_\alpha{}^\beta\delta_{r+s,0}$, and
 $[j^m_r,j^n_s]=-r\eta^{mn}\delta_{r+s,0}$,
for $ r,s\in{\bf Z}$.
The first and second terms in \opcurr\
acquire factors of $i$ and $(-i)(-1)$,
whereas the third acquires a factor of $(-i)^3(-1)(-1)$,
with the two minus signs arising from reversing the
order of the three fermionic fields and from the
mode reversal in $\partial\theta$.
Thus all three contributions transform with the
same factor of $i$.
A direct justification of these conjugation rules in
terms of the physical inner product on pure spinor
BRST cohomology is beyond the scope of this work.
See section 3 of \AisakaKazama\ for a discussion of the
subtleties associated with Hermitian conjugation and
the inner product in the pure spinor formalism.}
\eqn\opsusyadjoint{
 (\SUS_\alpha^I)^\dagger=i\SUS_\alpha^I,
 \qquad I=L,R.
}
This agrees with the choice of real form of the
supersymmetry algebra in equation (1) of Nahm \Nahm,
where the fermionic supersymmetry generators satisfy
$u^\dagger=iu$, while the bosonic generators of
spacetime and internal symmetries satisfy $g^\dagger=-g$.
In particular, the phase chosen in \opgamma\ ensures
that the Clifford generators are Hermitian,
\eqn\opgammaadjoint{
 (\Gamma_a^I)^\dagger
 =\sqrt2\,e^{-i\pi/4}u_a{}^\alpha i\SUS_\alpha^I
 =\Gamma_a^I.
}
One can now verify the Hermiticity of the covariant expressions
\opcontract\ and \opnull\ directly.
The Hermitian conjugate of a graded tensor product
of homogeneous operators is given by
\eqn\opgradedadjoint{
 (A\otimes B)^\dagger
 =(-1)^{|A||B|}A^\dagger\otimes B^\dagger.
}
Therefore, using the reality of the gamma matrices
and taking $k$ to be real, we obtain
\eqnn\opchargeadjoint
$$\eqalignno{
 q(k)^\dagger
 &=-{k_m\gamma^{m\,\alpha\beta}\over2k^2}
 (\SUS^L_\alpha)^\dagger\otimes
 (\SUS^R_\beta)^\dagger
 &\opchargeadjoint\cr
 &={k_m\gamma^{m\,\alpha\beta}\over2k^2}
 \SUS^L_\alpha\otimes\SUS^R_\beta\cr
 &=q(k).\cr
}$$
For massless states the same calculation holds with
$k_m/(2k^2)$ replaced by $n_m/(4k\cdot n)$ for real $n$.
Moreover, the composition rule in \optensorrules\
gives, for massive states,
\eqn\opchargesquared{
 q^2(k)=-{k_mk_n\over4(k^2)^2}
 \gamma^{m\,\alpha\beta}\gamma^{n\,\gamma\delta}
 (\SUS^L_\alpha\SUS^L_\gamma)\otimes
 (\SUS^R_\beta\SUS^R_\delta).
}
The same replacement in each factor gives $q_n^2(k)$
for massless states. In both cases self-adjointness follows
immediately from the Hermiticity of the charge,
\eqn\opchargesquaredadjoint{
 (q^2)^\dagger=q^\dagger q^\dagger=q^2.
}
In particular, eigenstates of $q^2$ corresponding to
distinct eigenvalues are orthogonal with respect to
the physical inner product \Sakurai.

\paragraph{Coefficient exchange and worldsheet parity} We distinguish the exchange of polarization coefficients $\mathsf P$
from worldsheet parity $\Omega$ (the graded interchange) on the
physical type IIB state space:
\eqnn\opexchange
$$\eqalignno{
 \mathsf P(u\otimes\widetilde v)&=v\otimes\widetilde u,
 &\opexchange\cr
 \Omega(u\otimes\widetilde v)&=(-1)^{|u||v|}v\otimes\widetilde u.
 \cr}$$
Here the two chiral spaces are identified in the same polarization
basis, and $|u|,|v|$ are the spacetime fermion parities of the
physical states. Both exchanges square to the identity.
Using the graded action \optensorrules\ in \opphysical\ gives
\eqnn\opexchangeproof
$$\eqalignno{
 \mathsf P q(u\otimes\widetilde v)
 &=-{i\over4}(-1)^{|u|}\sum_a
 (\Gamma_a v)\otimes\widetilde{(\Gamma_a u)},&\opexchangeproof\cr
 q\mathsf P(u\otimes\widetilde v)
 &=-{i\over4}(-1)^{|v|}\sum_a
 (\Gamma_a v)\otimes\widetilde{(\Gamma_a u)}.\cr}$$
Thus $\mathsf Pq=(-1)^{|u|+|v|}q\mathsf P$ on a homogeneous
input: the operators commute on spacetime bosons and anticommute
on spacetime fermions. The additional sign in $\Omega$ compensates
for this dependence on the input parity. In fact, applying $\Omega$
after $q$ contributes the sign $(-1)^{(|u|+1)(|v|+1)}$ in addition
to $(-1)^{|u|}$, whereas the reverse order contributes
$(-1)^{|u||v|+|v|}$. These signs are opposite. Consequently,
\eqn\opparityalgebra{
 \{\Omega,q\}=0,\qquad [\Omega,q^2]=[\mathsf P,q^2]=0,
}
and
\eqnn\opparityalgebraA
$$\eqalignno{
 [\mathsf P,q]&=0\quad\hbox{on spacetime bosons},&\opparityalgebraA\cr
 \{\mathsf P,q\}&=0\quad\hbox{on spacetime fermions}.
}$$
In the bosonic space, $q$ interchanges the NS--NS and R--R sectors,
preserving their symmetry under $\mathsf P$ but reversing their
worldsheet parity.

\paragraph{Rotations of the supercharges}
The construction of generators of internal symmetries as
bilinears in the supersymmetry generators goes back to
Nahm \Nahm, see in particular equations (80)--(82)
of that work. The charge operator \opphysical\ provides
an explicit realization of this construction for the
${\rm SO}(2)$ internal symmetry of the type IIB
supersymmetry algebra.

From \qGammas\ and \opgamma\ we have
\eqnn\covchargecommutators
$$\eqalignno{
 [q,\SUS^L_\alpha\otimes1]&={i\over2}(1\otimes\SUS^R_\alpha),
 &\covchargecommutators\cr
 [q,1\otimes\SUS^R_\alpha]&=-{i\over2}(\SUS^L_\alpha\otimes1).\cr
}$$
Thus $2q$ generates ${\rm SO}(2)$ rotations of the two
supersymmetry charges. Remarkably, this operator was
already obtained by Nahm in 1978 in a more general
setting \Nahm. Specializing his equation (82) to the
${\rm SO}(2)$ internal symmetry of the type IIB
supersymmetry algebra yields $g=2iq$ in his
anti-Hermitian conventions.

In the complex basis $\SUS^\pm_\alpha=\SUS^L_\alpha\otimes1
\pm i\,1\otimes\SUS^R_\alpha$ this reads
\eqn\complexchargecommutators{
 [q,\SUS^\pm_\alpha]=\pm{1\over2}\SUS^\pm_\alpha.
}
The two combinations raise and lower the charge by half a unit.

\paragraph{Coefficient exchange and the parity of the charge}
To relate the exchange of polarization coefficients to
the parity of the charge, consider the finite rotation
generated by $T=e^{i\pi q}$. Since \complexchargecommutators\
implies $q\SUS^\pm_\alpha=\SUS^\pm_\alpha(q\pm{1\over2})$,
we obtain
\eqn\complexfiniterotation{
 e^{i\pi q}\SUS^\pm_\alpha e^{-i\pi q}
 =\SUS^\pm_\alpha e^{i\pi(q\pm1/2)}e^{-i\pi q}
 =\pm i\SUS^\pm_\alpha.
}
In the real basis $((1\otimes S^R_\a),(S^L_\a\otimes1))$ this corresponds to a rotation by $\pi/2$,
\eqn\finiterotation{
 \SUS^L_\alpha\otimes1\ \longmapsto\ -1\otimes\SUS^R_\alpha,
 \qquad 1\otimes\SUS^R_\alpha\ \longmapsto\ \SUS^L_\alpha\otimes1 .
}
We can implement the same rotation by first reversing the
sign of the left-moving supercharge and then interchanging
the two sectors. Indeed, let $(-1)^{F_L}$ act on the first
factor by $(-1)^{|u|}$. By \opexchange\ the combined
operation is
\eqn\opturn{
 T=\Omega(-1)^{F_L},\qquad
 T(u\otimes\widetilde v)=(-1)^{|u|+|u||v|}
 v\otimes\widetilde u .
}
Conjugation by $\Omega$ interchanges the two odd generators
by the graded rule \optensorrules. Thus $T$ acts by
\finiterotation\ on the supercharges and agrees with $\mathsf P$
on bosonic states, for which $|u|=|v|$.
Restricting $T=e^{i\pi q}$ to
the bosonic states gives
\eqn\opdiscreteexchange{
\mathsf P=e^{i\pi q}\qquad\hbox{on spacetime bosons}.
}
Thus even and odd charges correspond to symmetric and antisymmetric
polarization coefficients. For some explicit examples, see \CompanionAmp.

\newnewsec\mlbench Covariant action of the $U(1)$ charge at the massless level

To evaluate $q$ and $q^2$ on the tensor product of two massless
open-string states using \opnull, we need the action of one and
two spacetime supersymmetry generators on the gluon and gluino.
We first explain how to read off the action of $\SUS_\alpha$
from the superspace equations of motion. We use the same
prescription at the first massive level in section~\msdatas.

\newsubsec\optranslation From superspace equations of motion to physical polarizations

The prescription applies at any mass level for which the
linearized superspace equations and the projectors onto the
independent physical polarizations are known.
At fixed momentum let $x^A=X^A|$ and $y^B=Y^B|$ be two such
polarizations, where the bar denotes evaluation at $\theta=0$
and $A,B$ collect the vector and spinor indices. Consider the
term proportional to $x$ in the equation for $Y$,
\eqn\opcomponentmap{
 D_\alpha Y^B|=(T_\alpha)^B{}_A x^A+\cdots,\qquad
 \delta y^B=\epsilon^\alpha(T_\alpha)^B{}_A x^A+\cdots.
}
In the second equation we used $\delta=\epsilon^\alpha\SUS_\alpha$
with the odd parameter on the left and the fact that $\SUS_\alpha$
and $D_\alpha$ agree at $\theta=0$ by \opder. The variation is
understood up to a gauge transformation restoring the chosen
representative.

Let $\Pi_X$ and $\Pi_Y$ project onto the physical wavefunctions
in this representative. We define the elementary states
$\mathsf x_A$ and $\mathsf y_B$ by the columns of these projectors,
\eqn\opprojectedstates{
 (\mathsf x_A)^C=(\Pi_X)^C{}_A,\qquad
 (\mathsf y_B)^D=(\Pi_Y)^D{}_B.
}
The index $A$ labels the state and $C$ labels a component
of its wavefunction. Since $\Pi_X x=x$ and $\Pi_Y y=y$,
the corresponding states have the expansions
\eqn\opstateexpansions{
 |x\rangle=x^A\mathsf x_A,\qquad |y\rangle=y^B\mathsf y_B.
}
The elementary states need only span the physical space.

For an input $x$, the contribution to the output in the
$Y$ sector can now be computed in two ways. Acting on the
first expansion in \opstateexpansions\ and comparing with
$|\delta y\rangle$ from \opcomponentmap\ gives, after
stripping off $\epsilon^\alpha$,
\eqn\opcompareactions{
 (-1)^{|x|}x^A\SUS_\alpha\mathsf x_A
 =(T_\alpha)^B{}_A x^A\mathsf y_B,
}
where only the $Y$ component is displayed. The sign arises
from moving $\SUS_\alpha$ past the coefficient $x^A$ of
Grassmann parity $|x|$.

To compare independent coefficients in \opcompareactions,
write $x^C=(\Pi_X)^C{}_A u^A$ with unconstrained $u^A$.
Since $(\Pi_X)^C{}_A\mathsf x_C=\mathsf x_A$ by idempotence,
the coefficient of $u^A$ gives the prescription
\eqn\opstaterule{
 \SUS_\alpha\mathsf x_A
 =(-1)^{|x|}(\Pi_X)^C{}_A(T_\alpha)^B{}_C\,\mathsf y_B.
}
One sums over all output superfields $Y$ whose equations
contain $x$. Thus one replaces the input wavefunction on
the right-hand side of each equation by its projector and
contracts the free indices on the left-hand side with the
corresponding elementary state. The output projector is
already included in $\mathsf y_B$ by \opprojectedstates.

\newsubsec\mlhs Supersymmetry transformations of the massless polarizations

The linearized SYM equations are \refs{\wittentwistor,\SiegelYI}
\eqnn\mlsymeom
$$\eqalignno{
 D_\alpha A_m&=(\gamma_m W)_\alpha+\partial_m A_\alpha,
 &\mlsymeom\cr
 D_\alpha W^\beta&={1\over4}(\gamma^{mn})_\alpha{}^\beta F_{mn},
 \qquad F_{mn}=\partial_m A_n-\partial_n A_m.\cr}$$
Let $v_m=A_m|$ and $\xi^\alpha=W^\alpha|$. In Harnad--Shnider
gauge $A_\alpha|=0$ \HarnadBC, so \opcomponentmap\ gives
\eqn\mlrawvariation{
 \delta v_m=\epsilon^\alpha\gamma_{m\,\alpha\rho}\xi^\rho,\qquad
 \delta\xi^\rho=-{i\over2}\epsilon^\alpha k_r v_s
 (\gamma^{rs})^\rho{}_\alpha.
}
Here we used $(\gamma^{rs})^\beta{}_\alpha
=\gamma^{[r\,\beta\rho}\gamma^{s]}_{\rho\alpha}
=-(\gamma^{rs})_\alpha{}^\beta$.

\paragraph{Wavefunctions and elementary states}
At fixed momentum the linearized SYM recursion determines the
unintegrated vertex from $v_m$ and $\xi^\alpha$ up to BRST-exact terms
(see appendix C of \BCJgauge). We denote the corresponding
gluon and gluino states by $|v\rangle$ and $|\xi\rangle$.
Their wavefunctions obey
\eqn\mlphysicaldata{
 k^m v_m=0,\qquad v_m\simeq v_m+k_m\omega,\qquad
 k_m\gamma^m_{\alpha\beta}\xi^\beta=0.
}
The wavefunctions $v_m,\xi^\alpha$ are denoted by $e_m,\chi^\alpha$
in \CompanionAmp.
In an orthonormal transverse basis we would write
$|v\rangle=v^i e_i$, where the $j$th component of the
wavefunction of $e_i$ is $(e_i)_j=\delta_{ji}$.
To implement \opprojectedstates\ with ten-dimensional indices,
choose $n^2=0$ with $k\cdot n\ne0$. The transverse metric
\eqn\mlscreen{
 \hat\eta^{mn}=\eta^{mn}-{k^m n^n+n^m k^n\over k\cdot n},
 \qquad \hat\gamma^m=\hat\eta^{mn}\gamma_n,\qquad
 \hat\eta^m{}_m=8
}
projects the gluon onto the representative with $n\cdot v=0$.
For the gluino we use the projector onto the kernel of
$k_m\gamma^m_{\alpha\beta}$,
\eqn\mlspinprojector{
 (\Pi_\chi)^\rho{}_\beta
 ={k_r n_s\over2k\cdot n}
 \gamma^{r\,\rho\sigma}\gamma^s_{\sigma\beta}.
}
Indeed, $k^2=0$ implies $k_m\gamma^m_{\alpha\rho}
(\Pi_\chi)^\rho{}_\beta=0$, and the Clifford algebra gives
\eqn\mlspinidentity{
 (\Pi_\chi)^\rho{}_\beta\xi^\beta
 =\xi^\rho-{n_s k_r\over2k\cdot n}
 \gamma^{s\,\rho\sigma}\gamma^r_{\sigma\beta}\xi^\beta
 =\xi^\rho
}
by the Dirac equation in \mlphysicaldata. Hence
$\Pi_\chi^2=\Pi_\chi$. Both projectors have rank eight.

The elementary states and the corresponding expansions
\opstateexpansions\ are therefore
\eqnn\mlprojectedstates
$$\eqalignno{
 (e_m)_r&=\hat\eta_{rm},\qquad
 |v\rangle=v^m e_m,&\mlprojectedstates\cr
 (\mathsf w_\beta)^\rho&=(\Pi_\chi)^\rho{}_\beta,\qquad
 |\xi\rangle=\xi^\beta\mathsf w_\beta.\cr}$$
In particular, $v^m\hat\eta_{rm}=v_r-k_r(n\cdot v)/(k\cdot n)
\simeq v_r$ for any transverse $v$.

\paragraph{Action of a single supersymmetry generator}
Applying \opstaterule\ to \mlrawvariation\ gives
\eqnn\mlprojectedaction
$$\eqalignno{
 \SUS_\alpha e_m
 &=-{i\over2}\hat\eta_{sm}k_r
 (\gamma^{rs})^\rho{}_\alpha\mathsf w_\rho,
 &\mlprojectedaction\cr
 \SUS_\alpha\mathsf w_\beta
 &=-(\Pi_\chi)^\rho{}_\beta
 \gamma^s_{\alpha\rho} e_s.\cr}$$
The first line follows from the variation of $\xi^\rho$
with $v_s$ replaced by $\hat\eta_{sm}$. The second follows
from the variation of $v_s$ with $\xi^\rho$ replaced by
$(\Pi_\chi)^\rho{}_\beta$ and a minus sign for the fermionic input.

For the amplitude calculations it is convenient to use
elementary gluinos $\chi^\beta$ whose wavefunctions are
independent of $n$. We define
\eqn\mlelempol{
 \chi^\beta=-{i\over2}k_r\gamma^{r\,\beta\rho}\mathsf w_\rho,
 \qquad
 (\chi^\beta)^\sigma=-{i\over2}k_r\gamma^{r\,\beta\sigma}.
}
The second equality follows from \mlspinidentity\ since
each column of $k_r\gamma^{r\,\beta\sigma}$ satisfies the
Dirac equation. Conversely, \mlspinprojector\ gives
\eqn\mlwfromchi{
 \mathsf w_\beta={i n_s\over k\cdot n}
 \gamma^s_{\beta\rho}\chi^\rho.
}
Indeed, taking the wavefunction of the right-hand side
reproduces $(\Pi_\chi)^\sigma{}_\beta$. Thus
\eqn\mlchiexpansion{
 |v\rangle=v^m e_m,\qquad
 |\xi\rangle={i\over k\cdot n}
 \xi^\rho n_s\gamma^s_{\rho\alpha}\chi^\alpha.
}
These relations between the two spanning sets require
no inverse of the momentum bispinor.

To express \mlprojectedaction\ in terms of $\chi^\beta$,
we use $k^s\hat\eta_{sm}=0$ in the first line and
\mlelempol\ in the second,
\eqnn\mlchangeofstates
$$\eqalignno{
 \SUS_\alpha e_m
 &=-{i\over2}k_r\gamma^{r\,\rho\beta}
 \hat\gamma_{m\,\beta\alpha}\mathsf w_\rho,
 &\mlchangeofstates\cr
 \SUS_\alpha\chi^\beta
 &={i\over2}k_r\gamma^{r\,\beta\rho}
 (\Pi_\chi)^\sigma{}_\rho\gamma^s_{\alpha\sigma}e_s
 ={i\over2}k_r(\gamma^r\gamma^s)^\beta{}_\alpha e_s.\cr}$$
In the last step we again used \mlspinidentity.
By \mlelempol\ and $k^s e_s=0$ we arrive at
\eqnn\mlcovsingle
$$\eqalignno{
 \SUS_\alpha e_m
 &=\hat\gamma_{m\,\alpha\beta}\chi^\beta,
 &\mlcovsingle\cr
 \SUS_\alpha\chi^\beta
 &={i\over2}k_r(\gamma^{rs})^\beta{}_\alpha e_s.\cr}$$

\paragraph{Two successive supersymmetry generators}
For a superfield $U$, \opder\ and \opanticomm\ imply
\eqn\msordering{
 \SUS_\alpha\SUS_\beta U|
 =D_\alpha D_\beta U|-ik_r\gamma^r_{\alpha\beta}U|
 =-D_\beta D_\alpha U|.
}
On the elementary states we apply \mlcovsingle\ twice, starting
with $\SUS_\beta$, and find
\eqnn\mlcovdouble
$$\eqalignno{
 \SUS_\alpha\SUS_\beta e_m
 &={i\over2}k_r\hat\gamma_{m\,\beta\rho}
       (\gamma^{rs})^\rho{}_\alpha e_s,&\mlcovdouble\cr
 \SUS_\alpha\SUS_\beta\chi^\rho
 &={i\over2}k_r(\gamma^{rs})^\rho{}_\beta
       \hat\gamma_{s\,\alpha\sigma}\chi^\sigma.\cr}$$
Using the Clifford algebra in the first line and
$\gamma^m_{\alpha(\beta}\gamma_{m\,\rho\sigma)}=0$ in the second,
we recover
\eqn\mlcovalgebra{
 \{\SUS_\alpha,\SUS_\beta\}e_m=-ik_r\gamma^r_{\alpha\beta}e_m,
 \qquad
 \{\SUS_\alpha,\SUS_\beta\}\chi^\rho
 =-ik_r\gamma^r_{\alpha\beta}\chi^\rho.
}

\newsubsec\mlbos The action of $q$ and $q^2$

For homogeneous open-string states $u,v$ the graded tensor
product in \opnull\ gives
\eqnn\mlcovtensor
$$\eqalignno{
 q(u\otimes\widetilde v)
 &=(-1)^{|u|}{n_r\gamma^{r\,\alpha\beta}\over4k\cdot n}
 (\SUS_\alpha u)\otimes(\SUS_\beta\widetilde v),
 &\mlcovtensor\cr
 q^2(u\otimes\widetilde v)
 &=-{n_r n_s\gamma^{r\,\alpha\beta}\gamma^{s\,\rho\sigma}
       \over16(k\cdot n)^2}
 (\SUS_\alpha\SUS_\rho u)\otimes
 (\SUS_\beta\SUS_\sigma\widetilde v).\cr}$$
The first action reverses the parity of $u$, hence the common
minus sign in the second line.

\paragraph{The action of $q$}
Substituting \mlcovsingle\ in \mlcovtensor\ we obtain
\eqnn\mlcovfirst
$$\eqalignno{
 q(e_m\otimes\widetilde e_n)
 &={n_r\over4k\cdot n}
 (\hat\gamma_m\gamma^r\hat\gamma_n)_{\alpha\beta}
 \chi^\alpha\otimes\widetilde\chi^\beta,&\mlcovfirst\cr
 q(\chi^\alpha\otimes\widetilde\chi^\beta)
 &=-{k_r\over8}
 (\g^r\hat\g^m\hat\g^n)^{\a\b}
 e_m\otimes\widetilde e_n,\cr
q(e_m\otimes \widetilde\chi^\a)
 &=-{i\over4}(\hat\gamma^r\hat\gamma_m)^\alpha{}_\beta
 \chi^\beta\otimes\widetilde e_r,\cr
 q(\chi^\alpha\otimes\widetilde e_m)
 &=+{i\over4}(\hat\gamma^r\hat\gamma_m)^\alpha{}_\beta
 e_r\otimes\widetilde\chi^\beta.\cr}$$
For example, in the second line the grading sign cancels the
minus sign from $i^2$. To obtain the coefficient of
$e_m\otimes\widetilde e_n$ we use
\eqn\mlcovimage{
 {k_r n_s k_t\over16k\cdot n}
 (\g^r\hat\g^m\g^s\hat\g^n\g^t)^{\alpha\beta}
 ={k_r n_s k_t\over16k\cdot n}
 (\hat\g^m\g^r\g^s\g^t\hat\g^n)^{\alpha\beta}
 =-{k_r\over8}(\g^r\hat\g^m\hat\g^n)^{\alpha\beta}.
 }
This gives the second line of \mlcovfirst\ since $\hat\g^m e_m=\g^m e_m$.

\paragraph{The action of $q^2$}
We now iterate \mlcovfirst\ to get, after straightforward algebra
\eqnn\mlcovsquare
$$\eqalignno{
 q^2(e_m\otimes\widetilde e_n)
 &=e_{[m}\otimes\widetilde e_{n]}
 +{1\over2}\hat\eta_{mn}e_r\otimes\widetilde e^r,
 &\mlcovsquare\cr
 q^2(\chi^\alpha\otimes\widetilde\chi^\beta)
 &=\chi^{[\alpha}\otimes\widetilde\chi^{\beta]}
 +{k_r\gamma^{r\,\alpha\beta}n_s\gamma^s_{\rho\sigma}
    \over4k\cdot n}\chi^\rho\otimes\widetilde\chi^\sigma,\cr
 q^2(e_m\otimes\widetilde\chi^\alpha)
 &={1\over4}e_m\otimes\widetilde\chi^\alpha
 +{1\over4}(\hat\gamma_m\hat\gamma^r)^\alpha{}_\beta
 e_r\otimes\widetilde\chi^\beta.\cr
q^2(\chi^\alpha\otimes\widetilde e_m)
 &={1\over4}\chi^\a \otimes\widetilde e_m
 +{1\over4}(\hat\gamma_m\hat\gamma^r)^\alpha{}_\beta
 \chi^\b\otimes\widetilde e_r.\cr
}$$
The fourth result follows immediately from the third, since $[\mathsf P,q^2]=0$.

\newsubsec\mlpol The massless polarizations

Before applying $q$ we fix the normalizations of the massless polarizations.

\paragraph{Normalization of the R--R polarizations}
The singlet, two-form and chiral four-form in
$\irrep{8}_c\otimes\irrep{8}_c$ are represented on the eight
physical spinor components by the identity and the antisymmetrized
products of two and four transverse gamma matrices, respectively.
We write the general R--R state as
\eqn\mlrrgeneral{
 {i n_r\over k\cdot n}
 \gamma^r_{\alpha\rho}M^\rho{}_\beta
 \chi^\alpha\otimes\widetilde\chi^\beta,\qquad
 M^\alpha{}_\beta
 =\phi\delta^\alpha_\beta
 +{1\over4} b_{mn}(\hat\gamma^{mn})^\alpha{}_\beta
 +{1\over96} c_{mnpq}(\hat\gamma^{mnpq})^\alpha{}_\beta.
}
The numerical coefficients have been chosen for
convenience. As we shall see below, with these
normalizations the action of $q$ relates the dilaton
and the NS--NS two-form to their respective R--R
partners of equal physical norm. The normalization
of the chiral four-form is conventional, since it
is annihilated by $q$.

\paragraph{Bosonic polarizations}
The graviton, NS--NS two-form and unit dilaton are
\eqnn\mlnsbasis
$$\eqalignno{
 h_{mn}&=e_{(m}\otimes\widetilde e_{n)}
 -{1\over8}\hat\eta_{mn}e_r\otimes\widetilde e^r,&\mlnsbasis\cr
 \mathsf b_{mn}&=e_{[m}\otimes\widetilde e_{n]},\cr
 \Phi&={1\over\sqrt8}e_r\otimes\widetilde e^r.\cr}$$
From \mlrrgeneral\ we obtain the unit axion, the R--R two-form
and the chiral four-form,
\eqnn\mlcovpartners
$$\eqalignno{
 A&={i n_r\gamma^r_{\alpha\beta}\over\sqrt8\,k\cdot n}
 \chi^\alpha\otimes\widetilde\chi^\beta,&\mlcovpartners\cr
 C^{(2)}_{mn}&={i n_r\over4k\cdot n}
 (\gamma^r\hat\gamma_{mn})_{\alpha\beta}
 \chi^\alpha\otimes\widetilde\chi^\beta,\cr
 C^{(4)}_{mnpq}&={i n_r\over4k\cdot n}
 (\gamma^r\hat\gamma_{mnpq})_{\alpha\beta}
 \chi^\alpha\otimes\widetilde\chi^\beta.\cr}$$
To compare the dilaton and axion on a given external leg,
we use the same scalar polarization coefficient $\phi$ for
the two states. The dilaton has wavefunction $\phi\hat\eta_{mn}$,
while the axion is obtained by setting
$M^\alpha{}_\beta=\phi\delta^\alpha_\beta$ in \mlrrgeneral.
The corresponding scalar states are
\eqnn\mlscalarstates
$$\eqalignno{
 |\phi\rangle&=\phi\hat\eta^{mn}e_m\otimes\widetilde e_n
 =\sqrt8\,\phi\Phi,&\mlscalarstates\cr
 |a\rangle&={i\phi n_r\over k\cdot n}\gamma^r_{\alpha\beta}
 \chi^\alpha\otimes\widetilde\chi^\beta=\sqrt8\,\phi A.\cr}$$
For the forms we use the contractions
\eqn\mlbosoncontractions{
 b=b^{mn}\mathsf b_{mn},\qquad
 C^{(2)}=b^{mn}C^{(2)}_{mn},\qquad
 C^{(4)}={1\over4!}c^{mnpq}C^{(4)}_{mnpq}.
}
Thus the coefficient of the four-form in $M$ is
$1/(4\cdot4!)=1/96$.

\paragraph{Fermionic polarizations}
The two mixed products are
\eqn\mlmixedbasis{
 U_m{}^\alpha=e_m\otimes\widetilde\chi^\alpha,\qquad
 V_m{}^\alpha=\chi^\alpha\otimes\widetilde e_m.
}
Both have a transverse vector index and an on-shell spinor index.
Each product contains $8\times8=64$ states, which decompose into
a gamma trace and a gamma-traceless vector-spinor.

Taking the gamma trace of each product gives the two dilatini
\eqnn\mldilatinobasis
$$\eqalignno{
 \Lambda_\alpha&={1\over\sqrt8}
 (\hat\gamma^m)_{\alpha\beta}
 e_m\otimes\widetilde\chi^\beta,&\mldilatinobasis\cr
 \widetilde\Lambda_\alpha&={1\over\sqrt8}
 (\hat\gamma^m)_{\alpha\beta}
 \chi^\beta\otimes\widetilde e_m.\cr}$$
Since $k_r\gamma^r\hat\gamma^m=-\hat\gamma^m k_r\gamma^r$,
both satisfy the Dirac equation with the opposite chirality
to the gluino.
Subtracting their contributions from \mlmixedbasis\ gives the
two gravitini
\eqnn\mlgravitinobasis
$$\eqalignno{
 \Psi_m{}^\alpha&=e_m\otimes\widetilde\chi^\alpha
 -{1\over\sqrt8}(\hat\gamma_m)^{\alpha\beta}\Lambda_\beta,
 &\mlgravitinobasis\cr
 \widetilde\Psi_m{}^\alpha&=\chi^\alpha\otimes\widetilde e_m
 -{1\over\sqrt8}(\hat\gamma_m)^{\alpha\beta}
 \widetilde\Lambda_\beta.\cr}$$
Indeed, $\hat\gamma^m\hat\gamma_m=8\,{\bf1}$ implies
$\hat\gamma^m\Psi_m=\hat\gamma^m\widetilde\Psi_m=0$.
This accounts for the $64-8=56$ polarizations of each gravitino.

\newsubsubsec\mlferm The charges of the massless supermultiplet

\paragraph{Bosonic charges}
Taking the trace and the antisymmetric part of the first line
of \mlcovsquare\ gives $q^2\Phi=4\Phi$ and $q^2b=b$, respectively,
where we used $\hat\eta^m{}_m=8$.

Anticommuting $n_r\gamma^r$ through $\hat\gamma_m$ in
\mlcovfirst\ and using \mlcovpartners\ gives
\eqnn\mlbosonaction
$$\eqalignno{
 q(e_m\otimes\widetilde e_n)
 &=-{n_r\over4k\cdot n}
 \big[\gamma^r(\hat\eta_{mn}{\bf1}+\hat\gamma_{mn})\big]_{\alpha\beta}
 \chi^\alpha\otimes\widetilde\chi^\beta
 &\mlbosonaction\cr
 &={i\over\sqrt2}\hat\eta_{mn}A+iC^{(2)}_{mn}.\cr}$$
The symmetric traceless part of \mlbosonaction\ vanishes, so
$qh_{mn}=0$. Since $n_r\hat\eta^{rs}=0$, the product
$n_r\gamma^r\hat\gamma_{mnpq}$ in \mlcovpartners\ is a pure
five-form. Its contraction with the one- and three-form parts
of the second line of \mlcovfirst\ vanishes, so $qC^{(4)}_{mnpq}=0$.

Taking the trace of \mlbosonaction\ and dividing by $\sqrt8$
gives $q\Phi$, while the antisymmetric part gives $q\mathsf b_{mn}$.
Applying $q$ once more and using $q^2\Phi=4\Phi$ and $q^2b=b$
gives the reverse transformations. Thus
\eqnn\mlRR
$$\eqalignno{
 q\Phi&=2iA,\qquad qA=-2i\Phi,&\mlRR\cr
 qb&=iC^{(2)},\qquad qC^{(2)}=-ib.\cr}$$
The equality of the physical norms within each pair
follows from the Hermiticity of $q$,
\eqnn\mlpartnernorms
$$\eqalignno{
 4\|A\|^2&=\|q\Phi\|^2
 =\langle\Phi,q^2\Phi\rangle=4\|\Phi\|^2,
 &\mlpartnernorms\cr
 \|C^{(2)}\|^2&=\|qb\|^2
 =\langle b,q^2b\rangle=\|b\|^2.\cr}$$
For a unit two-form polarization the normalized eigenstates are
\eqnn\mlsignedbosons
$$\eqalignno{
 Z_\pm &={\Phi\pm iA\over\sqrt2},\qquad qZ_\pm=\pm2Z_\pm, &\mlsignedbosons\cr
 B_\pm &={b\pm iC^{(2)}\over\sqrt2},\qquad qB_\pm=\pm B_\pm.\cr}$$
On the direct sum of the two copies of the $\irrep{28}$ the
projectors $(1\pm q)/2$ separate the states $B_\pm=(1\pm q)b/\sqrt2$.

\paragraph{Comparison with type IIB supergravity}
To compare the field strengths of $B_\pm$ with $G$ and $G^*$
of Green and Sethi \GreenSethi, we linearize around $\tau=i$
with vanishing background three-forms. In their notation
$F^1$ and $F^2$ are the NS--NS and R--R field strengths,
respectively. The two columns $V_+$ and $V_-$ of their
eq.~(A.10) are proportional to $(\tau,1)^t$ and $(\bar\tau,1)^t$.
Hence their eq.~(A.17) gives, up to overall constants,
\eqnn\mlGSthree
$$\eqalignno{
 G&=-\epsilon_{\alpha\beta}V^\alpha_+F^\beta
   \ \propto\ F^1-iF^2,\qquad qG=G,&\mlGSthree\cr
 G^*&=-\epsilon_{\alpha\beta}V^\alpha_-F^\beta
   \ \propto\ F^1+iF^2,\qquad qG^*=-G^*.\cr}$$
Adding and subtracting the two charge equations in \mlGSthree\
gives $qF^1=-iF^2$ and $qF^2=iF^1$ on the one-particle
polarizations. Once we identify $F^1$ with $db$, comparison with
$q(db)=i\,dC^{(2)}$ from \mlRR\ fixes $F^2$ to correspond to
$-dC^{(2)}$. With this relative sign we obtain
\eqn\mlGSmap{
 G\ \propto\ d(b+iC^{(2)})=\sqrt2\,dB_+,\qquad
 G^*\ \propto\ d(b-iC^{(2)})=\sqrt2\,dB_-.
}
Here $d$ acts on plane waves so that $(db)_{mnp}=3ik_{[m}b_{np]}$.

Similarly, writing $\tau=C^{(0)}+ie^{-\varphi}$, we identify
the unit dilaton and axion fluctuations $\delta\varphi$ and
$\delta C^{(0)}$ with $\Phi$ and $A$. At $\tau=i$
the holomorphic and anti-holomorphic fluctuations are therefore
\eqn\mlGSscalar{
 \delta\tau=A-i\Phi=-i\sqrt2\,Z_+,\qquad
 \delta\bar\tau=A+i\Phi=i\sqrt2\,Z_-.
}
In particular, $P=i\,d\tau/(2\,{\rm Im}\,\tau)$ in eq.~(A.16)
of \GreenSethi\ reduces to $dZ_+/\sqrt2$ at linear order
and carries charge $+2$.

\paragraph{Fermionic charges}
Using \mldilatinobasis\ and \mlgravitinobasis\ in the
third line of \mlcovsquare\ gives
\eqnn\mlmixedchargesquare
$$\eqalignno{
 q^2 U_m{}^\alpha
 &= {1\over4}U_m{}^\alpha
 +{\sqrt8\over4}(\hat\gamma_m)^{\alpha\beta}\Lambda_\beta
 &\mlmixedchargesquare\cr
 &= {1\over4}\Psi_m{}^\alpha
 +{9\over4\sqrt8}(\hat\gamma_m)^{\alpha\beta}\Lambda_\beta.\cr}$$
The gamma trace and the gamma-traceless part therefore have
squared charges $9/4$ and $1/4$, respectively. The same holds
for $V_m{}^\alpha$ by the fourth line of \mlcovsquare.

To determine the signed charges we use the last two lines of \mlcovfirst.
For example,
\eqn\mlcovmixedtrace{
 (\hat\gamma^r\hat\gamma_m)^\alpha{}_\beta V_r{}^\beta
 =2V_m{}^\alpha-\sqrt8(\hat\gamma_m)^{\alpha\beta}
 \widetilde\Lambda_\beta
 =2\widetilde\Psi_m{}^\alpha
 -{6\over\sqrt8}(\hat\gamma_m)^{\alpha\beta}
 \widetilde\Lambda_\beta.
}
Comparing the gamma trace and gamma-traceless parts in
\mlcovfirst\ we obtain
\eqnn\mlfermtransforms
$$\eqalignno{
 q\Lambda_\alpha&={3i\over2}\widetilde\Lambda_\alpha,\qquad
 q\widetilde\Lambda_\alpha=-{3i\over2}\Lambda_\alpha,
 &\mlfermtransforms\cr
 q\Psi_m{}^\alpha&=-{i\over2}\widetilde\Psi_m{}^\alpha,\qquad
 q\widetilde\Psi_m{}^\alpha={i\over2}\Psi_m{}^\alpha.\cr}$$
Suppressing the free indices, the eigenstates of $q$ are
\eqnn\mlcovfermcharges
$$\eqalignno{
 \Lambda_\pm&={\Lambda\pm i\widetilde\Lambda\over\sqrt2},
 \qquad q\Lambda_\pm=\pm{3\over2}\Lambda_\pm,&\mlcovfermcharges\cr
 \Psi_\pm&={\Psi\mp i\widetilde\Psi\over\sqrt2},
 \qquad q\Psi_\pm=\pm{1\over2}\Psi_\pm.\cr}$$

\paragraph{The massless charge spectrum}
Combining \mlsignedbosons\ and \mlcovfermcharges\ with the two
neutral polarizations gives the following spectrum. The third
column lists the corresponding fields of Green and Sethi
\GreenSethi\ in order of positive and negative charge. The
dimension counts the polarizations for each value of $q$.
$$\vcenter{\offinterlineskip
 \halign{\strut#\hfil\quad&\hfil$#$\hfil\quad&
 \hfil$#$\hfil\quad&\hfil$#$\hfil\quad&
 \hfil$#$\hfil\quad&\hfil$#$\hfil\cr
 State&\hbox{Polarization}&\hbox{Green and Sethi}&\hbox{Dimension}&q&q^2\cr
 \noalign{\smallskip\hrule\smallskip}
 Scalars&Z_\pm&\delta\tau,\ \delta\bar\tau&1&\pm2&4\cr
 Dilatini&\Lambda_\pm&\lambda,\ \lambda^*&8&\pm3/2&9/4\cr
 Two-forms&B_\pm&G,\ G^*&28&\pm1&1\cr
 Gravitini&\Psi_\pm&\psi_\mu,\ \psi_\mu^*&56&\pm1/2&1/4\cr
 Graviton&h_{mn}&h_{\mu\nu}&35&0&0\cr
 Chiral four-form&C^{(4)}_{mnpq}&C^{(4)}&35&0&0\cr}}$$
These charges agree with appendix A of \GreenSethi. Green and
Wen \GreenWenmodular\ use the opposite sign for the $U(1)$
generator, assigning $q_G=-1$ and $q_{\bar G}=+1$ in their
eq.~(A.20). The multiplicities
also follow from \opchargenumber\ with $d=8$, since the states
of occupation number $N$ have charge $(N-4)/2$ and multiplicity
$ {8\choose N}$. At $N=4$ the 70 states split into the graviton
and the chiral four-form.

\newsubsec\mlvertices Relative normalizations and three-point amplitudes

We now check the relative normalizations of the NS--NS and
R--R polarizations in \mlnsbasis\ and \mlcovpartners\ by
computing three-point amplitudes in the pure spinor formalism.
We denote the axion by $a$ and the chiral four-form by $c$.

From \mlelempol\ the wavefunction of the elementary
R--R state $\chi^\alpha\otimes\widetilde\chi^\beta$ is
\eqn\mlorderedbasis{
 (\chi^\alpha)^\rho(\widetilde\chi^\beta)^\sigma
 =-{1\over4}k_m\gamma^{m\,\alpha\rho}
 k_n\gamma^{n\,\beta\sigma}.
}
The decomposition of the bispinor into one-, three-
and five-forms follows from the Fierz identity (A.17)
of \MafraSchlottererReview.

Taking the wavefunction of the state in \mlrrgeneral\
and using \mlorderedbasis, we obtain
\eqnn\mlrrmatrix
$$\eqalignno{
 \xi^\rho\otimes\widetilde\xi^\sigma
 &={i n_r\over k\cdot n}
 \gamma^r_{\alpha\lambda}M^\lambda{}_\beta
 (\chi^\alpha)^\rho(\widetilde\chi^\beta)^\sigma
 &\mlrrmatrix\cr
 &=-{i k_m n_r k_s\over4k\cdot n}
 (\gamma^m\gamma^r M\gamma^s)^{\rho\sigma}
 =-{i\over2}k_m(M\gamma^m)^{\rho\sigma}.\cr}$$
In the last equality we used that $M$ contains only
even products of transverse gamma matrices and
$k_m n_r k_s\gamma^m\gamma^r\gamma^s
=2(k\cdot n)k_m\gamma^m$. Inserting $M$ from \mlrrgeneral\
into the last line of \mlrrmatrix\ gives
\eqnn\mlrawrrdict
$$\eqalignno{
 \left.\xi^\alpha\otimes\widetilde\xi^\beta\right|_a
 &=-{i\over2}\phi k_m\gamma^{m\,\alpha\beta},
 &\mlrawrrdict\cr
 \left.\xi^\alpha\otimes\widetilde\xi^\beta\right|_{C^{(2)}}
 &=-{i\over8}k_m b_{np}
       \gamma^{mnp\,\alpha\beta},\cr
 \left.\xi^\alpha\otimes\widetilde\xi^\beta\right|_c
 &=-{i\over192}k_m c_{npqr}
       \gamma^{mnpqr\,\alpha\beta}.\cr}$$
All three bispinors in \mlrawrrdict\ satisfy the Dirac
equation in each spinor slot and depend only on the
corresponding field strengths.

The factor $\phi$ in the axion wavefunction in \mlrawrrdict\
comes from $|a\rangle$ in \mlscalarstates. In the amplitudes
below we suppress the kets and write $\phi$ and $a$ for the
two external states.
In the companion paper \CompanionAmp\ we denote
$(b,C^{(2)})$ by $(b_0,C_0)$ and the gluino wavefunction
$\xi^\alpha$ by $\chi^\alpha$. In that notation the charge
transformations \mlRR\ and the bispinors \mlrawrrdict\
appear in equations (4.18) and (A.60), respectively.

\paragraph{Comparison with supergravity amplitudes}
Expanding the scalar matrix ${\cal M}$ in equations (6)
and (7) of Schwarz \SchwarzSL\ around $\tau=i$ gives
\eqn\mlschwarzscalar{
 {\cal M}={\bf1}+\pmatrix{-\phi&a\cr a&\phi\cr}+\cdots,
 \qquad
 {1\over4}{\rm tr}(\partial{\cal M}\partial{\cal M}^{-1})
 =-{1\over2}\big((\partial\phi)^2+(\partial a)^2\big)
 +\cdots.
}
The dilaton and axion therefore couple identically to
the graviton. Similarly, ${\cal M}|_{\tau=i}={\bf1}$ implies
identical gravitational couplings for the NS--NS and R--R
two-forms. Let us check whether the relative normalizations
derived in \mlrawrrdict\ reproduce these predictions.

Let $C^{(2)}_j$ denote the R--R partner of $b_j$ on leg $j$.
Evaluating the pure spinor bracket of three unintegrated
vertices on each chiral side and sewing the resulting
components using \mlrawrrdict, we obtain
\eqnn\mlrrcubic
$$\eqalignno{
 {\cal A}(a_1,a_2,h_3)&={\cal A}(\phi_1,\phi_2,h_3),
 &\mlrrcubic\cr
 {\cal A}(C^{(2)}_1,C^{(2)}_2,h_3)
 &={\cal A}(b_1,b_2,h_3),\cr
 {\cal A}(a_1,C^{(2)}_2,b_3)
 &={\cal A}(\phi_1,b_2,b_3)
 =-{\cal A}(\phi_1,C^{(2)}_2,C^{(2)}_3).\cr
}$$
The two R--R insertions contribute a minus sign when their
four odd open-string polarizations are brought into chiral
order. The first two lines reproduce the supergravity
predictions. They are insensitive to a change of sign of
either R--R polarization, whereas the third line tests
their relative sign in the conventions of \mlRR.

\paragraph{$U(1)$ charge conservation}
Since the massless three-point tree-level amplitude of
the type IIB superstring coincides with that of type IIB
supergravity, it conserves the continuous $U(1)$ charge.
Invariance under a simultaneous $U(1)$ rotation of the
three external states therefore implies, by \optotalcharge,
\eqn\mlcubicward{
 {\cal A}(qX_1,X_2,X_3)
 +{\cal A}(X_1,qX_2,X_3)
 +{\cal A}(X_1,X_2,qX_3)=0.
}
For external states of definite charge, \mlcubicward\
simply states that the amplitude vanishes unless
$q_{\rm tot}=0$. In the basis of real polarizations,
however, it relates amplitudes involving different
external states.

For example, taking $(X_1,X_2,X_3)=(\phi_1,a_2,h_3)$
and using \mlRR\ together with the neutrality
of the graviton, we obtain
\eqn\mlscalarward{
 2i{\cal A}(a_1,a_2,h_3)
 -2i{\cal A}(\phi_1,\phi_2,h_3)=0,
}
in agreement with the first line of \mlrrcubic.
Similarly, taking $(X_1,X_2,X_3)=(b_1,C^{(2)}_2,h_3)$
reproduces the second line.

A further example involving both the scalar and two-form
polarizations is obtained by taking
$(X_1,X_2,X_3)=(\phi_1,C^{(2)}_2,b_3)$.
Using \mlRR\ and dividing by $i$, we obtain
\eqn\mlmixedward{
 2{\cal A}(a_1,C^{(2)}_2,b_3)
 -{\cal A}(\phi_1,b_2,b_3)
 +{\cal A}(\phi_1,C^{(2)}_2,C^{(2)}_3)=0.
}
By the third line of \mlrrcubic\ the left-hand side
reduces to $(2-1-1){\cal A}(\phi_1,b_2,b_3)$.
Thus the explicit component calculation verifies
\mlmixedward\ without using it as an input.

Finally, taking $(X_1,X_2,X_3)=(b_1,c_2,b_3)$ in
\mlcubicward\ and using the neutrality of the R--R
four-form, $q c_2=0$, gives
\eqn\mlrrfourcheck{
 {\cal A}(C^{(2)}_1,c_2,b_3)
 =-{\cal A}(b_1,c_2,C^{(2)}_3).
}
Direct evaluation of the two amplitudes confirms
this relation.

\newnewsec\mssec Covariant action of the $U(1)$ charge at the first massive level

We now derive the analogues of \mlcovsingle, \mlcovdouble\
and \mlcovtensor\ at the first massive level. A new feature is
that the open-string bosons belong to two inequivalent
representations. Two successive supersymmetry transformations
can therefore turn a spin-two polarization into a three-form
and conversely. We keep both contributions in the tensorial
rules needed to evaluate $q^2$ on the closed string.

\newsubsec\msdatas Supersymmetry transformations of the massive polarizations

Write $g_{mn}=G_{mn}|$, $b_{mnp}=B_{mnp}|$,
$h_{m\beta}=H_{m\beta}|$. We now apply the prescription of
section~\optranslation\ to these three independent sets of
on-shell data in the first-massive vertex.
The fundamental massive superspace equations \CKVeom\ give
\eqnn\msinput
$$\eqalignno{
 D_\alpha H_{m\beta}|={}&-{9\over2}g_{mn}\gamma_{n\,\alpha\beta}
 -{3i\over2}k_a b_{bcm}\gamma_{abc\,\alpha\beta}
 +{i\over4}k_a b_{bcd}\gamma_{mabcd\,\alpha\beta},&\msinput\cr
 D_\alpha G_{mn}|={}&-{i\over18}k_a\big[
 (\gamma_{am})_\alpha{}^\beta h_{n\beta}
 +(\gamma_{an})_\alpha{}^\beta h_{m\beta}\big],\cr
 D_\alpha B_{mnp}|={}&-{1\over18}
 \big[\widehat\delta_{mr}\widehat\delta_{ns}
 (\gamma_{rs})_\alpha{}^\beta h_{p\beta}
 +\hbox{cyclic in }(m,n,p)\big].\cr}$$
Here $\widehat\delta_{mn}=\eta_{mn}+k_m k_n/M^2$ and $M^2=-k^2$.
We use $\alpha'M^2=1$.
The symmetric traceless tensor $g$, the three-form $b$ and the
gamma-traceless vector-spinor $h$ are transverse in every vector
slot. They carry the $\irrep{44}$, $\irrep{84}$ and $\irrep{128}$
of the massive little group, respectively.

To construct the elementary states as in \opprojectedstates\
we project each set of free indices. For the tensor projectors
see \refs{\hansenI,\hansenII}. For the vector-spinor we subtract
the gamma trace using $\widehat\gamma_m=\cdelta_{mn}\gamma^n$
and $\widehat\gamma^m_{\a\rho}\widehat\gamma_m^{\rho\b}=9\d_\a^\b$. This gives
\eqnn\littleprojectors
$$\eqalignno{
 \Pi^{mn}_{pq}
 &={1\over2}(\widehat\delta_{mp}\widehat\delta_{nq}
 +\widehat\delta_{mq}\widehat\delta_{np})
 -{1\over9}\widehat\delta_{mn}\widehat\delta_{pq},
 &\littleprojectors\cr
 \Pi^{mnp}_{abc}
 &=\widehat\delta_{m[a}
   \widehat\delta_{nb}\widehat\delta_{pc]},\cr
 (\Pi_{mn})_\alpha{}^\beta
 &=\widehat\delta_{mn}\delta_\alpha{}^\beta
 -{1\over9}\widehat\gamma_{m\,\alpha\gamma}
            \widehat\gamma_n^{\gamma\beta}.\cr
}$$
The symmetrizations and antisymmetrizations have unit weight.
The corresponding elementary polarizations are
\eqnn\elementaryfermionpols
$$\eqalignno{
 (\mathsf g_{ij})_{mn}&=\Pi^{mn}_{ij},\qquad
 (\mathsf b_{ijk})_{mnp}=\Pi^{mnp}_{ijk},&\elementaryfermionpols\cr
 (\mathsf h_m{}^\alpha)_{n\beta}&=(\Pi_{nm})_\beta{}^\alpha.\cr
}$$
In the last equation $n$ is the output vector index and $m$ is
the input index. These tensors form spanning sets. Idempotence
of the three projectors gives
\eqn\physicalpolarizationexpansion{
 g=g_{mn}\mathsf g_{mn},\qquad
 b=b_{mnp}\mathsf b_{mnp},\qquad
 h=h_{m\beta}\mathsf h_m{}^\beta.
}
We now apply \opstaterule\ just as in \mlprojectedaction.
For instance, to obtain $\SUS_\alpha\mathsf g_{mn}$ we replace
$g_{rs}$ by $\Pi^{rs}_{mn}$ in $D_\alpha H_{r\delta}|$
and contract the free indices $r,\delta$ with
$\mathsf h_r{}^\delta$. For $\SUS_\alpha\mathsf h_m{}^\gamma$
we replace $h_{s\delta}$ by $(\Pi_{sm})_\delta{}^\gamma$
in the last two equations of \msinput\ and include the minus
sign for a fermionic input. The two terms in $D_\alpha G_{rs}|$
give equal contributions by the symmetry of $\mathsf g_{rs}$,
as do the three cyclic terms in $D_\alpha B_{uvw}|$ by the
antisymmetry of $\mathsf b_{uvw}$. We thus obtain
\eqnn\tensorialsusy
$$\eqalignno{
 \SUS_\alpha\mathsf g_{mn}
 &=-{9\over2}\Pi^{rs}_{mn}
 \gamma^s_{\alpha\delta}\mathsf h_r{}^\delta,
 &\tensorialsusy\cr
 \SUS_\alpha\mathsf b_{mnp}
 &=\Pi^{uvw}_{mnp}k_t
 \bigg(-{3i\over2}\gamma^{tuv}_{\alpha\delta}\mathsf h_w{}^\delta
 +{i\over4}\gamma^{rtuvw}_{\alpha\delta}\mathsf h_r{}^\delta\bigg),\cr
 \SUS_\alpha\mathsf h_m{}^\gamma
 &={i\over9}k_t(\gamma^{tr})_\alpha{}^\delta
 (\Pi_{sm})_\delta{}^\gamma\mathsf g_{rs}
 +{1\over6}(\gamma^{uv})_\alpha{}^\delta
 (\Pi_{wm})_\delta{}^\gamma\mathsf b_{uvw}.\cr
}$$
In the last line the transverse projectors multiplying
$\gamma_{rs}$ in \msinput\ act trivially on $\mathsf b_{uvw}$.
These rules act directly on the
tensorial expressions for the irreducible embeddings given in appendix A of \CompanionAmp.

\paragraph{Two successive supersymmetry transformations}
Applying \tensorialsusy\ twice in the order fixed by
\msordering, we obtain the covariant action of the
product $\SUS_\alpha\SUS_\beta$ on the elementary physical polarizations.
Since the first transformation already produces physical polarizations,
the intermediate projectors act trivially. In particular the
spin-two coefficient of $\SUS_\beta\mathsf h_m{}^\gamma$ is traceless
once symmetrized, while the three-form coefficient must be
antisymmetrized. The resulting expressions are
\eqnn\tensorialsusydouble
$$\eqalignno{
 \SUS_\alpha\SUS_\beta\mathsf g_{mn}
 &=-\Pi^{rs}_{mn}\gamma^s_{\beta\delta}
 \bigg({i\over2}k_t(\gamma^{ta})_\alpha{}^\delta\mathsf g_{ar}
 +{3\over4}(\gamma^{ab})_\alpha{}^\delta\mathsf b_{abr}\bigg),
 &\tensorialsusydouble\cr
 \SUS_\alpha\SUS_\beta\mathsf b_{mnp}
 &=\Pi^{uvw}_{mnp}k_t\bigg[
 \gamma^{tuv}_{\beta\delta}
 \bigg({1\over6}k_l(\gamma^{la})_\alpha{}^\delta\mathsf g_{aw}
 -{i\over4}(\gamma^{ab})_\alpha{}^\delta\mathsf b_{abw}\bigg)\cr
 &\quad+\gamma^{rtuvw}_{\beta\delta}
 \bigg(-{1\over36}k_l(\gamma^{la})_\alpha{}^\delta\mathsf g_{ar}
 +{i\over24}(\gamma^{ab})_\alpha{}^\delta\mathsf b_{abr}\bigg)\bigg],\cr
 \SUS_\alpha\SUS_\beta\mathsf h_m{}^\gamma
 &=-{i\over2}k_t(\gamma^{t(r})_\beta{}^\eta
 (\Pi_{s)m})_\eta{}^\gamma
 \gamma^s_{\alpha\delta}\mathsf h_r{}^\delta\cr
 &\quad+{i\over24}k_t(\gamma^{[uv})_\beta{}^\eta
 (\Pi_{w]m})_\eta{}^\gamma
 \big(-6\gamma^{tuv}_{\alpha\delta}\mathsf h_w{}^\delta
 +\gamma^{rtuvw}_{\alpha\delta}\mathsf h_r{}^\delta\big).\cr
}$$
The symmetrization and antisymmetrization in the last equation account
for the intermediate spin-two and three-form polarizations.
All symmetrizations and antisymmetrizations have unit weight.

As a consistency check of the transformations
\tensorialsusydouble, we have verified that their
symmetric part reproduces the spacetime supersymmetry
algebra on each of the elementary physical polarizations,
\eqnn\chargemapalgebra
$$\eqalignno{
 \{\SUS_\alpha,\SUS_\beta\}\mathsf g_{mn}
 &=-ik_r\gamma^r_{\alpha\beta}\mathsf g_{mn},
 &\chargemapalgebra\cr
 \{\SUS_\alpha,\SUS_\beta\}\mathsf b_{mnp}
 &=-ik_r\gamma^r_{\alpha\beta}\mathsf b_{mnp},\cr
 \{\SUS_\alpha,\SUS_\beta\}\mathsf h_m{}^\gamma
 &=-ik_r\gamma^r_{\alpha\beta}\mathsf h_m{}^\gamma.\cr
}$$

\newsubsec\mschargeaction The action of $q$ and $q^2$

For bosonic open-string polarizations $u,v$ and fermionic
polarizations $h,h'$ the two actions of \opcontract\ are
\eqnn\chargefirsttensor
\eqnn\chargesecondtensor
$$\eqalignno{
 q(u\otimes\widetilde v)
 &={k_m\gamma^{m\alpha\beta}\over2k^2}
 (\SUS^L_\alpha u)\otimes
 (\SUS^R_\beta\widetilde v),
 &\chargefirsttensor\cr
 q(h\otimes\widetilde h')
 &=-{k_m\gamma^{m\alpha\beta}\over2k^2}
 (\SUS^L_\alpha h)\otimes
 (\SUS^R_\beta\widetilde h').
 &\chargesecondtensor\cr
}$$
Consequently, the square of the charge operator acts as
\eqn\covariantchargealgorithm{
 q^2(u\otimes\widetilde v)
 =-{k_mk_n\over4(k^2)^2}
 \gamma^{m\alpha\beta}\gamma^{n\gamma\delta}
 (\SUS^L_\alpha\SUS^L_\gamma u)\otimes
 (\SUS^R_\beta\SUS^R_\delta\widetilde v).
}
The same expression holds on an R--R tensor product, since
the grading signs of the two successive actions have product $-1$
in either sector. Together with \tensorialsusy\ and \tensorialsusydouble,
these equations allow us to evaluate the action of $q$
and $q^2$ directly on the massive irreducible embeddings.
We use them in \CompanionAmp\ to
determine the action of the $U(1)$ charge on the irreducible massive
polarizations of type IIB string theory.

\newnewsec\endsect Conclusions

We have constructed a momentum-dependent $U(1)$ charge
operator for the type IIB superstring in terms of the
left- and right-moving spacetime supersymmetry charges
of the pure spinor formalism.
Its compatibility with the BRST charge ensures that it acts
on physical cohomology, where the massless construction is
independent of the auxiliary reference vector.

The explicit massless transformations determine the charges and
the relative phases of the NS--NS and R--R components of the
charge eigenstates. The three-point
amplitudes reproduce the relative normalizations of the
supergravity couplings and satisfy the $U(1)$ Ward identities.
The same construction at the first massive level gives covariant
replacement rules for the spin-two, three-form and vector-spinor
polarizations. The two successive transformations in
\tensorialsusydouble\ allow us to act directly on an irreducible
embedding without choosing a particular component. In the companion
paper \CompanionAmp\ we use these rules to classify the complete
first-massive bosonic spectrum and explain the polarization dependence
of the four-point kinematic relations first observed in \massiveoneloop.

\bigskip
\noindent{\bf Acknowledgements:} OpenAI's GPT-6 model was used to assist with the calculations and
derivations. CRM is responsible for the scientific content.

\appendix{A}{Ten-dimensional gamma matrices in a Majorana--Weyl basis}
\applab\gammaapp

\noindent We give an explicit real basis in which the rank of the
momentum bispinor in section~\opcov\ can be read off directly.
With $\eta^{mn}={\rm diag}(-1,1,\ldots,1)$ the two symmetric
$16\times16$ chiral blocks of the Dirac matrices obey
\eqn\cliff{
 \gamma^m_{\alpha\beta}\gamma^{n\,\beta\rho}
 +\gamma^n_{\alpha\beta}\gamma^{m\,\beta\rho}
 =2\eta^{mn}\delta_\alpha{}^\rho.
}
The reality of this basis allows the two chiral spinors to be
taken real. The spinor index positions distinguish the two blocks. In
this appendix we split $\alpha=(a,\dot a)$ into the two
eight-dimensional chiral spinors of $\Spin(8)$ associated with
the transverse directions $i=1,\ldots,8$. In this basis
\eqn\weybasis{
\eqalign{
(\gamma^0)^{\a\beta} & =\pmatrix{
			 1_{8\times 8} & 0            \cr
			       0       & 1_{8\times 8}
			 }\cr
(\gamma^i)^{\a\beta} & =\pmatrix{
			 0      & \sigma^i_{a\dot{a}}            \cr
			 \sigma^i_{\dot{b}b}       & 0
			 }\cr
(\gamma^9)^{\a\beta} & =\pmatrix{
			 1_{8\times 8} & 0            \cr
			       0       & -1_{8\times 8}
			 }
}\eqalign{
(\gamma^0)_{\a\beta}&  = \pmatrix{
			 -1_{8\times 8} & 0            \cr
			       0       & -1_{8\times 8}
			 }\cr
(\gamma^i)_{\a\beta}&  =  \pmatrix{
			 0      & \sigma^i_{a\dot{a}}            \cr
			 \sigma^i_{\dot{b}b}       & 0
			 }	 \cr
(\gamma^9)_{\a\beta}&  = \pmatrix{
			 1_{8\times 8} & 0            \cr
			       0       & -1_{8\times 8}
			 }	\cr
}}
Here $1_{8\times8}$ denotes the identity and $2_{8\times8}$
below denotes twice the identity. The spatial matrices with
opposite spinor index positions have the same numerical entries.

Defining
\eqn\gammapm{
\g^{\pm} = (\g^0\pm\g^9)
}
we get
\eqn\gammapmexp{
\eqalign{
(\gamma^+)^{\a\beta} & =\pmatrix{
			 2_{8\times 8}      & 0            \cr
			 0      & 0
			 } \cr
(\gamma^-)^{\a\beta} & =\pmatrix{
			 0      & 0            \cr
			 0      & 2_{8\times 8}
			 }
}\qquad
\eqalign{
(\gamma^+)_{\a\beta}& =	\pmatrix{
			 0      & 0            \cr
			 0       & -2_{8\times 8}
			 }	 \cr
(\gamma^-)_{\a\beta}& =	\pmatrix{
			 -2_{8\times 8}      & 0            \cr
			 0       & 0
			 }
}}
The transverse blocks in \weybasis\ have entries
$\sigma^i_{a\dot b}$ and $\sigma^i_{\dot b a}=\sigma^i_{a\dot b}$
for $i=1,\ldots,8$. We choose
\eqn\paulim{
\eqalign{
\sigma^1_{a\dot{a}} & = \varepsilon \otimes \varepsilon \otimes \varepsilon \cr
\sigma^2_{a\dot{a}} & = 1 \otimes \tau^1 \otimes \varepsilon \cr
\sigma^3_{a\dot{a}} & = 1 \otimes \tau^3 \otimes \varepsilon \cr
\sigma^4_{a\dot{a}} & = \tau^1 \otimes \varepsilon \otimes 1 \cr
}\qquad\eqalign{
\sigma^5_{a\dot{a}} & = \tau^3 \otimes \varepsilon \otimes 1 \cr
\sigma^6_{a\dot{a}} & = \varepsilon \otimes 1 \otimes \tau^1 \cr
\sigma^7_{a\dot{a}} & = \varepsilon \otimes 1 \otimes \tau^3 \cr
\sigma^8_{a\dot{a}} & = 1 \otimes 1 \otimes 1
}}
where $\tau^i$ are the Pauli matrices and $\varepsilon = i\tau^2$. They satisfy
\eqnn\paulisq
$$\eqalignno{
\sigma^i_{a\dot{a}}\sigma^j_{\dot{a}b} + \sigma^j_{a\dot{a}}\sigma^i_{\dot{a}b}
&=2\delta^{ij}\delta_{ab}, \hskip1cm i,j=1,{\ldots} 8 &\paulisq\cr
\sigma^i_{\dot{a}a}\sigma^j_{a\dot{b}} + \sigma^j_{\dot{a}a}\sigma^i_{a\dot{b}}
&=2\delta^{ij}\delta_{\dot{a}\dot{b}} \cr
\sigma^i_{\dot{a}b}\sigma^i_{a\dot{c}} + \sigma^i_{\dot{a}a}\sigma^i_{b\dot{c}}
&=2\delta_{ab}\delta_{\dot{a}\dot{c}}
}$$
Finally, multiplying the nine spatial matrices in \weybasis\
gives $\gamma^1\cdots\gamma^9={\bf1}_{16}$.

\appendix{B}{Independence of the massless charge on the auxiliary vector}
\applab\nullapp

\noindent
In this appendix we show that the action of the massless
charge operator \opnull\ on physical BRST cohomology is
independent of the choice of auxiliary vector $n^m$.
The proof follows directly from the supersymmetry
transformations of the massless open-string polarizations
derived in section~\mlhs.

\paragraph{The kernel of the momentum bispinor}
We first show that the supersymmetry generators satisfy
\eqn\nullsusykernel{
 k_m\gamma^{m\,\alpha\beta}\SUS_\alpha\simeq0,
}
where $\simeq$ denotes equality on physical BRST cohomology.
Since the elementary gluon and gluino polarizations
$e_m$ and $\chi^\alpha$ span the massless cohomology
by \mlchiexpansion, it suffices to verify
\nullsusykernel\ on these two sets of states.

In the spinor moving frame formalism the identity (B.1)
is manifest in the realization of the supersymmetry
generator given in (A.5) of Bandos \BandosII, by virtue
of the massless Dirac equation (4.7) of that reference.
Here we will derive it directly from the action of the
supersymmetry generators on the physical BRST cohomology.

For the gluon, the first equation of \mlcovsingle\
implies
\eqnn\nullgluon
$$\eqalignno{
 k_r\gamma^{r\,\beta\alpha}\SUS_\alpha e_m
 &=k_r\gamma^{r\,\beta\alpha}
 \hat\gamma_{m\,\alpha\rho}\chi^\rho,
 &\nullgluon\cr
 &=-\hat\gamma_m^{\beta\alpha}
 k_r\gamma^r_{\alpha\rho}\chi^\rho=0,\cr
}$$
where we used $k^r\hat\eta_{rm}=0$ and the Dirac
equation for $\chi^\rho$.

Similarly, for the gluino the second equation of
\mlcovsingle\ gives
\eqnn\nullgluino
$$\eqalignno{
 k_m\gamma^{m\,\beta\alpha}\SUS_\alpha\chi^\rho
 &={i\over2}k_m k_r
 (\gamma^{rs})^\rho{}_\alpha
 \gamma^{m\,\alpha\beta}e_s,
 &\nullgluino\cr
 &={i\over2}k_m k_r
 (\gamma^r\gamma^s\gamma^m)^{\rho\beta}e_s\cr
 &={i\over2}\big(2k^s k_r\gamma^{r\,\rho\beta}
 -k^2\gamma^{s\,\rho\beta}\big)e_s=0,\cr
}$$
where we used $k^s e_s=0$ and $k^2=0$.
This establishes \nullsusykernel\ in either chiral
sector.

\paragraph{Independence of the auxiliary vector}
Consider two auxiliary vectors $n^m$ and $n^{\prime m}$
such that $k\cdot n\ne0$ and $k\cdot n'\ne0$, and define
\eqn\nullvectordifference{
 r_m={n_m\over k\cdot n}
 -{n'_m\over k\cdot n'},\qquad k\cdot r=0.
}
By \opnull\ the difference between the corresponding
charge operators is
\eqn\nullchargedifference{
 q_n(k)-q_{n'}(k)
 ={1\over4}r_m\gamma^{m\,\alpha\beta}
 \SUS^L_\alpha\otimes\SUS^R_\beta.
}
Using the Clifford algebra together with $k\cdot r=0$,
we obtain
\eqnn\nullcliffordidentity
$$\eqalignno{
 r_m\gamma^{m\,\alpha\beta}
 &={k_m n_p r_s\over2k\cdot n}
 \big(\gamma^m\gamma^p\gamma^s
 +\gamma^p\gamma^m\gamma^s\big)^{\alpha\beta},
 &\nullcliffordidentity\cr
 &={k_m n_p r_s\over2k\cdot n}
 \big(\gamma^m\gamma^p\gamma^s
 -\gamma^p\gamma^s\gamma^m\big)^{\alpha\beta}.\cr
}$$
Substituting \nullcliffordidentity\ into
\nullchargedifference, the first term vanishes by
\nullsusykernel\ in the left-moving sector and the
second by the same identity in the right-moving
sector. We therefore conclude that
\eqn\nullchargeindependent{
 \boxeqn{q_n(k)\simeq q_{n'}(k).}
}

\ninepoint
\listrefs
\bye